\documentclass[aps,pra,reprint,superscriptaddress,amsmath,amssymb,floatfix,longbibliography]{revtex4-2}
\usepackage[T1]{fontenc}
\usepackage{lmodern}
\usepackage{graphicx}
\usepackage[expansion=false]{microtype}
\usepackage{xcolor}
\definecolor{referenceblue}{RGB}{0,0,255}
\usepackage[colorlinks=true,linkcolor=referenceblue,citecolor=referenceblue,urlcolor=referenceblue]{hyperref}
\graphicspath{{figures/}{./}}
\newcommand{\CZZ}{\ensuremath{\mathrm{CZZ}}}
\newcommand{\CZ}{\ensuremath{\mathrm{CZ}}}
\newcommand{\Tr}{\operatorname{Tr}}
\newcommand{\Id}{\mathbb{I}}
\AtBeginDocument{\lefthyphenmin=3\righthyphenmin=3}
\begin{document}
\title{Logical performance of erasure-aware quantum memories\texorpdfstring{\\}{ }with a native three-qubit Rydberg gate}
\author{Jia Zheng}
\affiliation{Department of Physics, Zhejiang Normal University, Jinhua 321004, China}
\author{Le-Jiang Yu}
\affiliation{Department of Physics, Zhejiang Normal University, Jinhua 321004, China}
\author{Chao Gao}
\email{gaochao@zjnu.edu.cn}
\affiliation{Department of Physics, Zhejiang Normal University, Jinhua 321004, China}
\affiliation{Zhejiang Institute of Photoelectronics \& Zhejiang Institute for Advanced Light Source, Jinhua 321004, China}

\begin{abstract}
Native multiqubit gates can compress quantum error-correction circuits, yet fewer gates need not lead to fewer logical errors. We investigate when replacing two $\CZ$ gates with a native three-qubit Rydberg $\CZZ$ gate improves logical performance. For metastable $^{171}\mathrm{Yb}$, we derive site-resolved erasure--Pauli channels from Lindblad dynamics, including multi-atom erasures and correlated phase errors induced by a shared pulse. With erasure-aware decoding, the native circuits raise per-gate fault thresholds by $35$--$44\%$ across CSS and XZZX surface codes and a hybrid-fusion cluster-state memory. At the subthreshold operating points studied, the native and reference circuits break even at $\CZZ$-to-$\CZ$ fault probability ratios of about $1.5$ for the planar codes and $2$ for the cluster. Both $\CZZ$ pulses under study incur more Rydberg exposure than two $\CZ$ gates and show no clear intrinsic logical advantage. Compression can nevertheless reduce logical failure by removing noisy auxiliary operations. Whether it does so depends on where these faults occur, how they propagate, and the Pauli structure of unflagged errors. These results provide quantitative guidance for the design and use of native multiqubit gates in quantum memories.
\end{abstract}
\maketitle

\section{Introduction}
\label{sec:introduction}
Quantum error correction (QEC) allows a quantum memory to protect information encoded across many physical qubits~\cite{shor1995,steane1996,terhal2015}. Each operation used to detect errors can itself introduce faults~\cite{fowler2012,stephens2014,acharya2025}. In a typical stabilizer measurement, for example, an ancilla interacts successively with several data qubits. A native multiqubit gate can replace several of these interactions with a single operation~\cite{cong2022,old2025,pecorari2025}. A single fault during that operation can introduce correlated errors on several data qubits. We ask when this compression lowers the logical failure probability of a quantum memory.

In neutral-atom arrays, coherent transport and mid-circuit control have enabled programmable logical circuits~\cite{bluvstein2022,graham2022,lis2023,norcia2023,bluvstein2024}. Experiments have achieved coherent control of thousands of qubits~\cite{manetsch2025} and trapped about $11\,000$ atoms~\cite{wang2026metasurface}. Rydberg interactions support a range of entangling protocols~\cite{morgado2021,zhao2017,jandura2022,pelegri2022,jin2024,yu2026geometric}, including experimentally demonstrated two- and three-qubit gates~\cite{levine2019,evered2023}. A common building block for stabilizer measurements and resource-state preparation consists of two controlled-$Z$ ($\CZ$) gates that share a control. The spatial dependence of Rydberg blockade allows a single global pulse to implement their product as a native three-qubit $\CZZ$ gate~\cite{stein2026}. The two implementations enact the same ideal operation but populate the Rydberg state differently.

In the weak-decay regime, the decay probability is proportional to the time-integrated Rydberg population. The logical cost of a decay depends in part on the information available to the decoder. Erasure conversion uses an encoding in which dominant decay processes cause detectable leakage from the computational subspace~\cite{wu2022,kubica2023,chou2024}. Knowledge of the affected sites helps distinguish faults with identical syndromes but different logical effects~\cite{grassl1997,gu2025,baranes2026}. Experiments have detected leakage or atom loss in strontium~\cite{scholl2023} and cesium~\cite{chow2024} arrays. In ytterbium-171 ($^{171}\mathrm{Yb}$), nuclear-spin qubits encoded in the metastable $^{3}P_0$ manifold have enabled mid-circuit erasure conversion~\cite{ma2023} and its use in logical circuits~\cite{zhang2026}. When leakage originates from only one computational basis state, reinitializing the flagged atom in that state restricts the local Pauli error to a possible phase flip~\cite{wu2022,sahay2023}. During a shared pulse, one decay can alter the blockade on nearby atoms and trigger multiple flags. Even when only the control is flagged, the two surviving targets can acquire correlated phase errors.

For two-qubit Rydberg gates, preserving a high fraction of detectable errors~\cite{jandura2023} and suppressing leakage propagation~\cite{jandura2026} can improve logical performance. In cluster-state architectures, propagated errors can also be located using the geometry of the resource state and a final leakage measurement~\cite{yu2026}. Old \textit{et al.}~\cite{old2025} showed that three-qubit gates enable fault-tolerant stabilizer measurements in unrotated surface codes and can raise the threshold when two- and three-qubit gates have equal fidelities. Pecorari \textit{et al.}~\cite{pecorari2025} designed Rydberg pulses for the same two-target operation studied here, simulated surface-code stabilizer measurements under Rydberg decay, and discussed the potential reduction in erasure-conversion overhead. Relative gate-quality requirements have also been investigated in measurement-free QEC, together with applications of three-qubit gates to Floquet codes~\cite{locher2026}. In an erasure-aware memory, identical flags can accompany different errors on the surviving atoms. For each memory, we use the joint distribution of flags and residual errors to determine the ratio of $\CZZ$ to $\CZ$ fault probabilities at which the two circuits have equal logical failure probabilities below threshold.

Two of the three memories we study use repeated stabilizer measurements on a planar array~\cite{dennis2002,fowler2012}. The Calderbank--Shor--Steane (CSS) surface code uses separate $X$ and $Z$ checks. The XZZX surface code combines both operators in each bulk check and can exploit a net bias toward phase errors~\cite{bonilla2021,sahay2023}. Comparing them tests how the checks respond to biased erasures and round dephasing. The third memory uses measurements on a three-dimensional XZZX cluster state to propagate logical information~\cite{raussendorf2007,claes2023}. Adapting the hybrid-fusion scheme of Sahay \textit{et al.}~\cite{sahay2023}, we screen small resource rings for erasures before joining them through fusion measurements and deterministic gates~\cite{bartolucci2023}. This separates faults that lead to a rejected ring from those that reach the assembled cluster.

We derive the joint erasure--Pauli distributions of both gates from Lindblad dynamics for metastable $^{171}\mathrm{Yb}$ qubits. All three memories show similar increases in the per-gate threshold, yet the cluster tolerates a larger relative $\CZZ$ fault probability below threshold. At one subthreshold operating point in the cluster, screening the rings for erasures reverses the ordering of the circuits. At this point, correlated target phase flips reduce logical failure when the decoder accounts for their cancellation in the measured parity. For the pulses studied here, prolonged Rydberg exposure offsets the savings in gate count. Removing noisy auxiliary operations can still favor the native circuit, even at unchanged circuit depth.

Sections~\ref{sec:gate} and~\ref{sec:channel} describe the gate and its noise model. We compare the memory circuits in Sec.~\ref{sec:results}, evaluate the pulses and auxiliary faults in Sec.~\ref{sec:hardware_phase}, and discuss the implications and open questions in Secs.~\ref{sec:conclusion} and~\ref{sec:outlook}.

\section{Native Three-Qubit Rydberg Gate}
\label{sec:gate}

\begin{figure}[t]
\centering
\includegraphics[width=\linewidth]{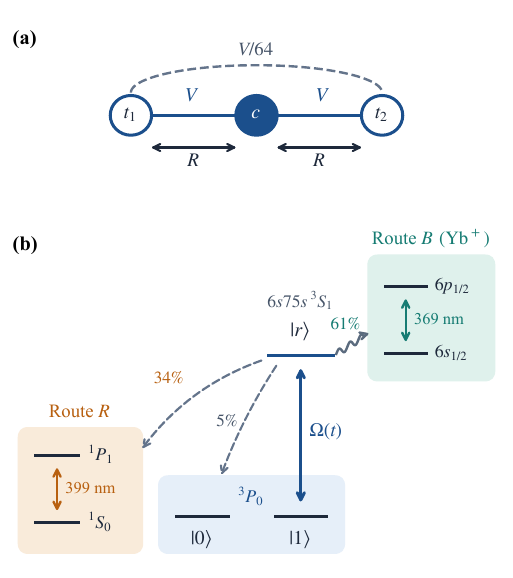}
\caption{Collinear gate geometry and $^{171}\mathrm{Yb}$ erasure-readout scheme.
(a) Three-atom arrangement with the filled control circle $c$ midway between open target circles $t_1$ and $t_2$ at spacing $R$, giving van der Waals shifts $V$ and $V/64$.
(b) Relevant $^{171}\mathrm{Yb}$ levels~\cite{wu2022}. The drive $\Omega(t)$ couples $|1\rangle$ in ${}^{3}P_0$ to the $6s75s\,{}^{3}S_1$ Rydberg state $|r\rangle$, while $|0\rangle$ remains dark. Decays from $|r\rangle$ return to ${}^{3}P_0$ with $5\%$ probability, populate low-lying states with $34\%$ probability for $399\,\mathrm{nm}$ ${}^{1}S_0\leftrightarrow{}^{1}P_1$ imaging along route $R$, or transfer with $61\%$ probability to nearby Rydberg states that autoionize alongside residual $|r\rangle$ for $369\,\mathrm{nm}$ $\mathrm{Yb}^+$ $6s_{1/2}\leftrightarrow 6p_{1/2}$ imaging along route $B$.}
\label{fig:atoms}
\end{figure}

\begin{figure*}[t]
\centering
\includegraphics[width=\textwidth]{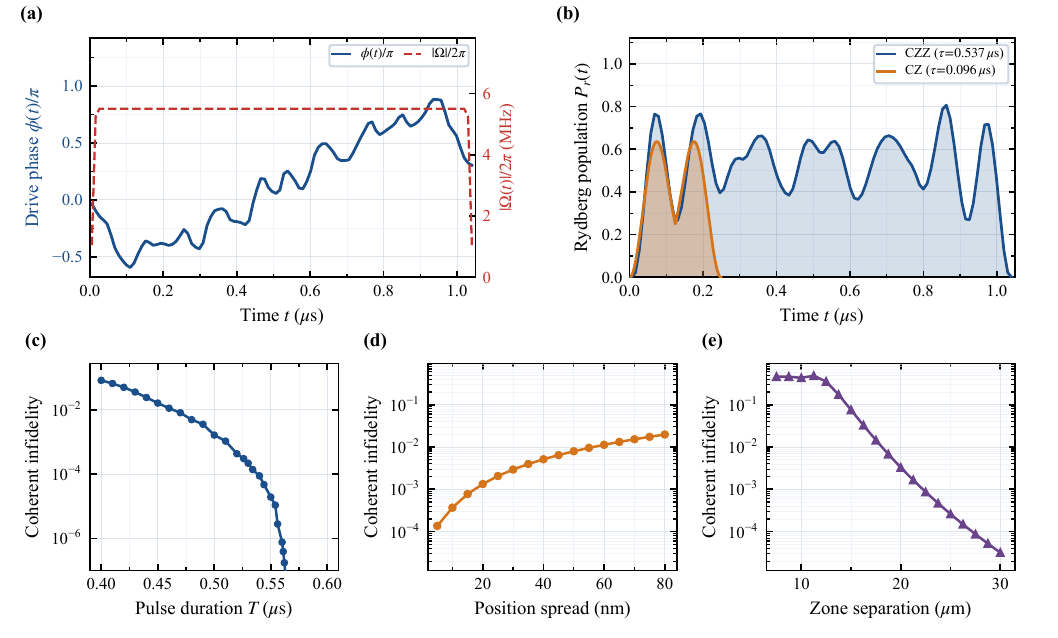}
\caption{Coherent pulse synthesis, Rydberg exposure, duration scan, and spatial sensitivity of the $^{171}\mathrm{Yb}$ $\CZZ$ gate.
(a) Drive phase $\phi(t)/\pi$ (solid) and Rabi amplitude $|\Omega(t)|/2\pi$ (dashed) of the $1.05\,\mu\mathrm{s}$ $\CZZ$ pulse.
(b) Mean number $P_r(t)$ of Rydberg excitations, summed over participating atoms and averaged over computational basis inputs, for the baseline $\CZZ$ and matched $\CZ$ pulses. The legend gives the integrated times $\tau$.
(c) Minimum coherent infidelity at each duration $T$ for fixed $|\Omega|_{\max}$. The $0.60\,\mu\mathrm{s}$ pulse in Table~\ref{tab:gate_comparison} comes from a separate search that includes decay.
(d) Mean coherent infidelity versus per-axis atomic position spread.
(e) Per-gate coherent infidelity between two simultaneously driven gates versus zone separation.}
\label{fig:gate_characterization}
\end{figure*}

A native $\CZZ$ gate implements $U_{\CZZ}=\CZ_{c,t_1}\CZ_{c,t_2}$ in a single pulse. The decay probability depends on how long the atoms occupy the Rydberg state during the pulse. We compare one $\CZZ$ with two successive $\CZ$ gates in a zoned $^{171}\mathrm{Yb}$ array~\cite{bluvstein2022,bluvstein2024}. The baseline gates share an atomic transition, peak Rabi frequency, and control--target spacing. We keep the two-pulse $\CZ$ reference~\cite{levine2019} fixed when reoptimizing the $\CZZ$ waveform and spacing.

In the entangling zone of Fig.~\ref{fig:atoms}(a), the control $c$ is a distance $R$ from each target, $t_1$ and $t_2$, which are separated by $2R$. We use the same effective isotropic van der Waals coefficient $C_6$ at both distances~\cite{saffman2010}. The control--target shift is then $V=C_6/R^6$ and the target--target shift is $V/64$. This difference allows a global phase-modulated pulse to address both control--target pairs selectively~\cite{jandura2022,stein2026}.

The computational basis states $|0\rangle$ and $|1\rangle$ are encoded in the $m_F=-1/2$ and $m_F=+1/2$ nuclear-spin sublevels of the metastable $6s6p\,{}^{3}P_0$ ($F=1/2$) clock manifold of $^{171}\mathrm{Yb}$~\cite{wu2022,ma2023}. Experiments have coherently transferred entangled states from the Rydberg manifold to this metastable nuclear-spin manifold~\cite{senoo2026}. In a bias magnetic field, a global $\sigma^+$-polarized ultraviolet laser resonantly couples $|1\rangle$ via a single-photon transition to the Zeeman-resolved Rydberg state $|r\rangle=|6s75s\,{}^{3}S_1,F=3/2,m_F=+3/2\rangle$~\cite{ma2023,peper2025}. We neglect off-resonant excitation from $|0\rangle$ to Zeeman-detuned Rydberg sublevels so that $|0\rangle$ remains dark under the drive, while decays out of the qubit manifold are heralded optically [Fig.~\ref{fig:atoms}(b)]. In the rotating frame ($\hbar=1$), the coherent three-atom Hamiltonian reads
\begin{equation}
	H(t)=\frac{1}{2}\sum_{j=1}^{3}
	\left[\Omega(t)|1\rangle_j\langle r|+\mathrm{H.c.}\right]
	+\sum_{j<k}V_{jk}n_jn_k,
	\label{eq:ham}
\end{equation}
where $j=1,2,3$ labels $(c,t_1,t_2)$, $n_j=|r\rangle_j\langle r|$, $\Omega(t)=|\Omega(t)|e^{i\phi(t)}$, $V_{12}=V_{13}=V$, and $V_{23}=V/64$. Following Ref.~\cite{wu2022} and $^{171}\mathrm{Yb}$ Rydberg spectroscopy~\cite{ma2023,peper2025}, we set $C_6/2\pi=5.0\times 10^6\,\mathrm{MHz}\,\mu\mathrm{m}^6$ and $|\Omega|_{\max}/2\pi=5.5\,\mathrm{MHz}$. We neglect angular dependence and short-range pair-state mixing at $R$ and $2R$~\cite{peper2025}. At the baseline spacing $R=5.18\,\mu\mathrm{m}$, the control--target shift $V/2\pi=258\,\mathrm{MHz}$ strongly blockades simultaneous control--target excitation, whereas the target--target shift $V_{23}/2\pi=4.0\,\mathrm{MHz}$ is comparable to $|\Omega|_{\max}/2\pi$ and enters the Hamiltonian without a perturbative expansion.

Optimizing a piecewise-constant phase profile with smooth amplitude ramps yields the $T_{\CZZ}\simeq 1.05\,\mu\mathrm{s}$ pulse in Fig.~\ref{fig:gate_characterization}(a). Up to local $Z$ rotations, it restores all computational basis populations at $T_{\CZZ}$ while imparting $\pi$ phases to both control--target pairs and cancelling the target--target and irreducible three-body phases. Under the same drive amplitude and spacing $R$, a constant-detuning symmetric two-pulse $\CZ$ reference~\cite{levine2019} takes $T_{\CZ}\simeq 0.25\,\mu\mathrm{s}$. Both gates achieve coherent infidelities below $10^{-8}$ (Appendix~\ref{app:pulse_phase}). To quantify susceptibility to Rydberg decay from the coherent dynamics alone, we evaluate for each $n_g$-qubit gate ($n_g=2$ for $\CZ$ and $3$ for $\CZZ$) of duration $T$ the integrated Rydberg time~\cite{jandura2022,jandura2023}
\begin{equation}
\begin{aligned}
	\tau&=\int_0^{T} P_r(t)\,dt,\\
	P_r(t)&=\frac{1}{2^{n_g}}\sum_{x\in\{0,1\}^{n_g}}\sum_{j=1}^{n_g}\langle\psi_x(t)|n_j|\psi_x(t)\rangle,
\end{aligned}
	\label{eq:tau_r}
\end{equation}
where $|\psi_x(t)\rangle$ is the state evolved coherently under the corresponding gate Hamiltonian from computational basis input $|x\rangle$, $P_r(t)$ is the resulting input-averaged Rydberg population summed over all $n_g$ gate atoms, and $\tau$ is the total integrated time spent in $|r\rangle$ during the pulse. In the baseline solution, cancelling the target--target phase requires substantial excitation [Fig.~\ref{fig:gate_characterization}(b)]. The shared pulse accumulates $\tau_{\CZZ}=0.537\,\mu\mathrm{s}$, about $2.8$ times the combined exposure $2\tau_{\CZ}=0.192\,\mu\mathrm{s}$ of the two gates it replaces.

We optimize the pulse using two criteria (Appendix~\ref{app:pulse_phase}). At fixed peak drive and spacings of $4.85$--$5.60\,\mu\mathrm{m}$, the shortest pulse we find with coherent infidelity $1-F_{\mathrm{loc}}<10^{-6}$ lasts $0.56\,\mu\mathrm{s}$ [Fig.~\ref{fig:gate_characterization}(c)]. A second search over duration and spacings of $4.75$--$5.38\,\mu\mathrm{m}$ minimizes $(1-F_{\mathrm{loc}})+\Gamma\tau$, where $\Gamma$ is the Rydberg decay rate. Among the pulses tested, this criterion selects $T=0.60\,\mu\mathrm{s}$ and $R=4.75\,\mu\mathrm{m}$. Its exposure of $0.270\,\mu\mathrm{s}$ still exceeds that of the $\CZ$ pair by a factor of $1.41$.

Although a native $\CZZ$ gate addresses both targets simultaneously, both pulses used in our memory simulations take longer than the two successive $\CZ$ gates they replace ($2T_{\CZ}=0.498\,\mu\mathrm{s}$). At a comparable duration of $0.50\,\mu\mathrm{s}$, the lowest coherent infidelity found in our search is $1.65\times10^{-3}$. Simultaneous excitation introduces an additional constraint. Even when the control is in $|0\rangle$, the targets can acquire a conditional phase through their mutual interaction $V_{23}$. The global pulse must cancel this phase while generating a $\pi$ phase for each control--target pair. The attainable duration also depends on the available controls. With separate drives for the control and targets, perfect control--target blockade, and negligible target--target interactions, Pecorari \textit{et al.}~\cite{pecorari2025} obtained $T|\Omega|_{\max}=10.27$. The shortest pulse found in our search with $1-F_{\mathrm{loc}}<10^{-6}$ gives $T|\Omega|_{\max}=19.35$.

Atomic motion changes both pair shifts, and simultaneous pulses can couple neighboring gate zones. For the baseline waveform, the mean coherent infidelity stays below $4\times10^{-4}$ for a Gaussian position spread of $10\,\mathrm{nm}$ per axis [Fig.~\ref{fig:gate_characterization}(d)]. The simulated crosstalk contribution per gate falls below $3\times10^{-4}$ beyond a zone spacing of $25\,\mu\mathrm{m}$ [Fig.~\ref{fig:gate_characterization}(e)]. Motion and crosstalk can introduce unflagged errors.

\section{Site-Resolved Gate Error Model}
\label{sec:channel}

\begin{table}[t]
\caption{Decay-limited gate channels for metastable $^{171}\mathrm{Yb}$ at $\Gamma=5680\,\mathrm{s}^{-1}$ and $f_Q=5.1\%$. We report the duration $T$, integrated Rydberg time $\tau$, fault probability $p$, erasure fraction $R_e$, and intrinsic ratio $\rho_0=p_{\CZZ}/p_{\CZ}$. Both $\CZZ$ pulses use the same $\CZ$ reference. The spacing is $5.18\,\mu\mathrm{m}$ for the baseline gates and $4.75\,\mu\mathrm{m}$ for the shorter $\CZZ$.}
\label{tab:gate_comparison}
\footnotesize
\setlength{\tabcolsep}{3.1pt}
\begin{ruledtabular}
\begin{tabular}{lccccc}
Gate & $T$ ($\mu\mathrm{s}$) & $\tau$ ($\mu\mathrm{s}$) & $p$ ($10^{-3}$) & $R_e$ (\%) & $\rho_0$ \\
\hline
$\CZ$ & 0.249 & 0.096 & 0.542 & 97.49 & --- \\
$\CZZ$ (baseline) & 1.045 & 0.537 & 3.037 & 97.38 & 5.60 \\
$\CZZ$ (short) & 0.600 & 0.270 & 1.537 & 97.74 & 2.83 \\
\end{tabular}
\end{ruledtabular}
\end{table}

\begin{figure*}[t]
	\centering
	\includegraphics[width=\textwidth]{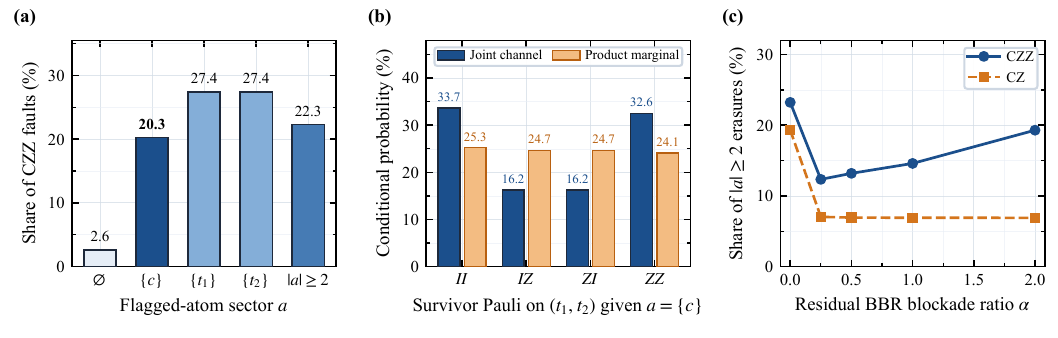}
	\caption{Fault structure of the baseline $\CZZ$ pulse.
(a) Fraction of all gate faults with each flag set $a$. The empty set denotes unflagged faults.
(b) Four dominant two-target Pauli outcomes conditioned on a control-only flag, compared with the product of the single-target marginals. Each probability refers to the full conditional distribution.
(c) Fraction of flagged events involving multiple atoms ($|a|\ge 2$) versus residual blockade ratio $\alpha$ for the $\CZZ$ and matched $\CZ$ gates in the five-level model.}
	\label{fig:erasure_conditioned_structure}
\end{figure*}

Rydberg decay sets the intrinsic fault rate in our model. A decay into a non-interacting state also removes the blockade on neighboring atoms during the pulse. To model both effects for the gates of Sec.~\ref{sec:gate}, we evolve the $n_g$-atom density operator $\hat{\rho}$ in the four-level basis $\{|0\rangle,|1\rangle,|r\rangle,|e\rangle\}$ according to
\begin{equation}
	\frac{d\hat{\rho}}{dt}=-i[H(t),\hat{\rho}]+\sum_{j,\nu}\Big(L_{j,\nu}\hat{\rho} L_{j,\nu}^{\dagger}-\tfrac{1}{2}\{L_{j,\nu}^{\dagger}L_{j,\nu},\hat{\rho}\}\Big),
	\label{eq:lindblad}
\end{equation}
where $H(t)$ is the corresponding $n_g$-atom gate Hamiltonian and $|e\rangle$ represents non-interacting leakage states outside the qubit manifold on each atom. The local jump operators $L_{j,\nu}$ on atom $j\in\{1,\dots,n_g\}$ ($\nu\in\{0,1,e\}$) are
\begin{equation}
\begin{aligned}
	L_{j,0}&=\sqrt{\Gamma f_Q/2}\,|0\rangle_j\langle r|,\\
	L_{j,1}&=\sqrt{\Gamma f_Q/2}\,|1\rangle_j\langle r|,\\
	L_{j,e}&=\sqrt{\Gamma(1-f_Q)}\,|e\rangle_j\langle r|,
\end{aligned}
	\label{eq:jumps}
\end{equation}
with Rydberg decay rate $\Gamma$ and qubit-manifold branching fraction $f_Q$ split equally between $|0\rangle$ and $|1\rangle$. For the $n=75$ Rydberg state of $^{171}\mathrm{Yb}$, $\Gamma=5680\,\mathrm{s}^{-1}$ and $f_Q=5.1\%$, so $94.9\%$ of decays leave the qubit manifold~\cite{wu2022}. Propagating all $4^{n_g}$ computational basis operators gives a numerical Kraus representation of the maps from $\{|0\rangle,|1\rangle\}^{\otimes n_g}$ to $\{|0\rangle,|1\rangle,|r\rangle,|e\rangle\}^{\otimes n_g}$, checked against direct propagation in Appendix~\ref{app:channel_reconstruction}.

After each complete entangling gate we assume ideal site-resolved detection [Fig.~\ref{fig:atoms}(b)]. Projection onto $\{|0\rangle,|1\rangle\}$ or $\{|r\rangle,|e\rangle\}$ on each atom gives a set $a$ of flagged sites. We reset these sites to $|1\rangle$~\cite{wu2022,ma2023}, compensate local phases, remove the ideal gate action, and Pauli twirl each branch. Since $|0\rangle$ is dark, leakage selects the $|1\rangle$ component. After twirling, the reset on each flagged site is equivalent to an independent, equiprobable choice of $I$ or $Z$~\cite{sahay2023}. We retain the joint probability $\Pr(a,P)$ of the flag set and the Pauli string $P$ on the surviving atoms.

Every nonempty flag set counts as a fault. In the absence of flags, only a nonidentity Pauli string counts. The gate fault probability $p$ and the fraction $R_e$ of faults that are flagged are therefore
\[
 p=1-\Pr(\varnothing,I),\qquad
 R_e=\frac{\Pr(a\ne\varnothing)}{p}.
\]
The branching fraction $1-f_Q$ refers to a single decay. Residual $|r\rangle$ population can trigger a flag even if no atom ends in $|e\rangle$, and a decay back into the qubit manifold can leave an unflagged identity component. Thus $R_e$ can exceed $1-f_Q$.

In the weak-decay regime, $p\simeq\Gamma\tau$. The reconstructed channels in Table~\ref{tab:gate_comparison} give $\rho_0=5.60$ for the baseline $\CZZ$ and $2.83$ for the shorter pulse. With decay alone and ideal detection, over $97\%$ of faults are flagged. In measured $^{171}\mathrm{Yb}$ two-qubit gates, roughly one third of gate errors were detected as erasures~\cite{ma2023,zhang2026}. Laser, motional, and detection errors can contribute to this difference. We explore lower $R_e$ in Sec.~\ref{sec:hardware_phase}. In the decay model, unflagged bit flips on multiple atoms require at least two decays back into the qubit manifold. Their individual Pauli probabilities are below $10^{-10}$ for the baseline gates (Appendix~\ref{app:erasure_reduction}).

Figures~\ref{fig:erasure_conditioned_structure}(a) and~\ref{fig:erasure_conditioned_structure}(b) resolve the faults of the baseline $\CZZ$ pulse. Although multiple decays within one pulse are negligible at $\Gamma T\ll 1$, $22.3\%$ of $\CZZ$ faults flag two or three atoms. This can occur when one atom jumps into $|e\rangle$ and stops blockading its neighbors. The neighbors can then retain $|r\rangle$ population at the end of the pulse and trigger additional flags. On surviving atoms the dominant effect is a phase shift of $|1\rangle$ relative to the dark state. Bit-flip components ($X$ or $Y$) carry less than $2\%$ of the conditional weight in every single-erasure sector. If the control decays from $|r\rangle$ to $|e\rangle$ during the pulse, both targets lose the blockade exerted by the control at the same instant. Their phases can then be correlated through the common decay time. A control-only flag ($20.3\%$ of faults) can also arise from residual $|r\rangle$ population. For the baseline pulse reconstructed in Appendix~\ref{app:pairedcontrols} and a maximally mixed input, we project the final control state separately onto $|e\rangle$ and $|r\rangle$, with both targets in the qubit manifold. These two contributions account for $96.3\%$ and $3.7\%$ of control-only flags, respectively. Conditioned on the flag alone, the joint probabilities of $II$ and $ZZ$ reach $33.7\%$ and $32.6\%$ while $IZ$ and $ZI$ drop to $16.2\%$ each, compared with $24\%$--$25\%$ for independent target dephasing.

The four-level model represents all decay products outside the qubit manifold by a noninteracting state $|e\rangle$ and tracks the residual population in $|r\rangle$ separately. In $^{171}\mathrm{Yb}$, radiative decay (route $R$, $34\%$ of decays) populates low-lying states with negligible Rydberg coupling~\cite{wu2022}. Blackbody-radiation (BBR) transitions (route $B$, $61\%$) populate nearby Rydberg levels that can still interact with an atom in $|r\rangle$. To test the effect of this residual interaction, we introduce a fifth state $|r'\rangle$ for route $B$ and vary its interaction with $|r\rangle$ as $\alpha V_{jk}$, with $\alpha\in[0,2]$ (Appendix~\ref{app:bbr_sensitivity}).

In a first-order quantum-jump expansion, varying $\alpha$ redistributes the probabilities of flag patterns and survivor errors at fixed gate fault probability and erasure fraction. Figure~\ref{fig:erasure_conditioned_structure}(c) shows the fraction of flagged gates with multiple flags. For $\CZ$, $V\gg|\Omega|_{\max}$, so the residual shift $\alpha V$ restores blockade after a BBR jump for all sampled values $\alpha\ge 0.25$. Almost all double erasures then come from route $R$. For $\CZZ$, the fraction initially falls for the same reason, then rises as $\alpha V_{23}$ approaches $|\Omega|_{\max}$. This shift is too weak to blockade the second target but can detune its return to $|1\rangle$, leaving population in $|r\rangle$ at readout.

For $\alpha\ge 0.25$ in our scan, both gates have a smaller fraction of multi-atom erasures than at $\alpha=0$. This fraction is about two to three times as high for $\CZZ$ as for $\CZ$. When only the control is flagged, the targets' phase errors remain positively correlated throughout the scan. We use the four-level model with a noninteracting leakage state in the memory simulations.

The microscopic model determines the joint distribution $\Pr(a,P)$ of erasure flags and residual Pauli errors, which the gate fault probability and erasure fraction alone do not specify. This distribution retains multi-atom erasures and correlations among surviving atoms. For example, given a control-only flag in the baseline $\CZZ$ gate, the probability of flipping the two-target $X$-measurement parity is $33.1\%$, compared with $50.0\%$ for independent errors with the same marginals (Sec.~\ref{sec:cluster}).

Pauli twirling removes coherences between Pauli components and replaces input-dependent flag probabilities by their averages over the computational subspace. The two inputs with Bell-state targets in Table~\ref{tab:input_state_erasure} have similar total erasure probabilities, yet their control-only flag probabilities differ by a factor of $2.36$. We propagate errors through the circuit and sample new faults independently at each gate, neglecting correlations between gates due to shared fluctuations.

The intrinsic gate channels include Rydberg decay throughout each pulse at the nominal atomic positions and drive settings. The logical simulations omit errors from atomic motion, imperfect pulse control, and interzone crosstalk for both gate sets.

\section{Quantum-Memory Performance}
\label{sec:results}

Each memory has a reference circuit using only $\CZ$ gates and a native circuit that replaces eligible pairs by $\CZZ$ gates. The native circuit retains $\CZ$ gates at planar boundaries and between cluster layers. We compare logical failure probabilities $p_L$ within each memory. For the planar codes, we use Stim~\cite{gidney2021} to construct detector responses, evaluate both logical readout bases on the same fault sample after $d$ rounds, and count a failure if either recovery fails.

For the periodic cluster, we track two spatial logical parities in a Pauli frame. Each parity is the product of edge-qubit $X$ outcomes across a cut spanning all $L$ layers. The cut intersects both matching graphs, so a winding on either graph flips the same measured parity. Let $w_\mu^{(g)}$ denote the winding parity of the combined error and recovery chains in direction $\mu=x,y$ on graph $g=0,1$ (even or odd layers). We count a failure if either measured parity is reversed,
\begin{equation}
 \ell_\mu=w_\mu^{(0)}\oplus w_\mu^{(1)},\qquad
 p_L=\Pr\big[(\ell_x,\ell_y)\ne(0,0)\mid\mathcal A\big],
 \label{eq:cluster_logical_failure}
\end{equation}
where $\mathcal A$ denotes assembly from accepted rings. Equal windings in the same direction cancel in these observables. For the unscreened circuits in Fig.~\ref{fig:decoding_overheads}(a), we omit the conditioning on $\mathcal A$. Appendix~\ref{app:pairedcontrols} compares this definition with a stricter criterion that counts any nonzero spatial winding on either graph. The sizes $d$ and $L$ thus refer to different memory tasks.

We perform two scans. To extract the per-gate threshold $p_{\mathrm{th}}$, we vary a common fault probability $p$ for all entangling gates, including unreplaced $\CZ$ gates, and set the round dephasing probability to $p_{Z,\mathrm{idle}}=0.5\,p$. To find the break-even ratio $\rho_*$, we fix a subthreshold $p_{\CZ}$ for every $\CZ$ gate in both circuits and hold $p_{Z,\mathrm{idle}}=0.5\,p_{\CZ}$ fixed. We then vary only $p_{\CZZ}$ until the two circuits have equal $p_L$. The value of $\rho=p_{\CZZ}/p_{\CZ}$ at the crossing defines $\rho_*$. Both scans preserve the relative weights of faults in each baseline channel (Table~\ref{tab:gate_comparison} and Appendix~\ref{app:erasure_reduction}).

We take state preparation, single-qubit gates, measurements, and erasure detection to be ideal and defer auxiliary faults to Sec.~\ref{sec:hardware_phase}. Between rounds, magnetic-field and trap-induced phase drift dominate nuclear-spin relaxation~\cite{wu2022,ma2023,norcia2023}. We model this drift by independent $Z$ errors with probability $p_{Z,\mathrm{idle}}$.

\begin{figure}[tp]
	\centering
	\includegraphics[width=\linewidth]{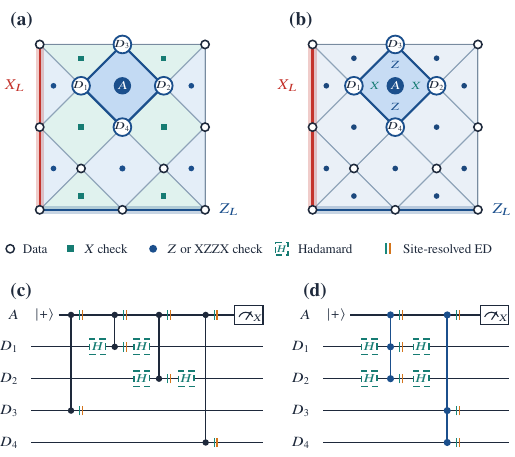}
	\caption{Planar surface-code layouts and syndrome-extraction circuits.
(a) Distance-$3$ standard CSS surface code. Squares and filled circles mark the ancillas for $X$ and $Z$ checks, respectively.
(b) Distance-$3$ planar XZZX surface code. Filled circles mark XZZX check ancillas.
In (a,b), open circles mark data qubits, and the highlighted checks identify ancilla $A$, horizontal neighbors $D_1,D_2$, and vertical neighbors $D_3,D_4$. The colored boundary lines mark the supports of the logical operators $X_L$ and $Z_L$.
(c,d) Circuits for the highlighted XZZX check, using four $\CZ$ gates in (c) or two collinear $\CZZ$ gates in (d). Hadamard pairs on $D_1,D_2$ implement the horizontal $X$ couplings. The green and amber marks indicate site-resolved erasure detection (ED) on the participating qubits after each entangling gate.}
	\label{fig:css_surface_scheme}
\end{figure}
We use PyMatching~v2~\cite{higgott2025} to decode by minimum-weight perfect matching (MWPM) with the Sparse Blossom algorithm (Appendix~\ref{app:schedules_decoding}). Site-resolved decoding updates the edge weights using the subset of atoms flagged at each gate. Gate-pooled decoding uses only the presence of a flag at the gate and sets all associated edge weights to zero if any atom is flagged.

\subsection{Planar Surface-Code Memories}
\label{sec:surface}

\begin{figure}[tp]
	\centering
	\includegraphics[width=\linewidth]{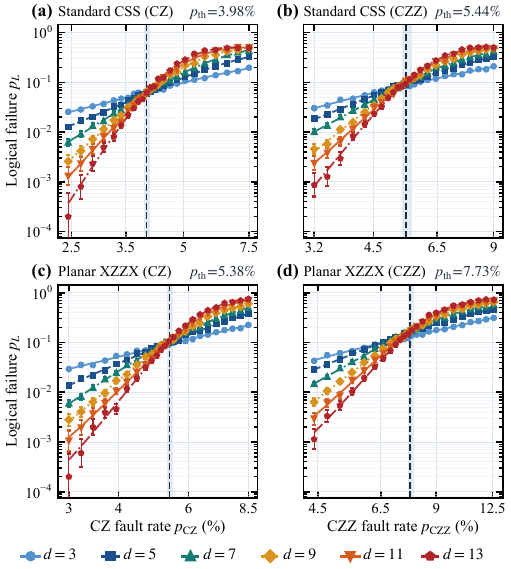}
	\caption{Planar threshold scans for $d=3,5,\ldots,13$ with site-resolved decoding.
(a,b) CSS thresholds for $\CZ$ and native circuits are $3.98\%$ and $5.44\%$.
(c,d) The corresponding XZZX thresholds are $5.38\%$ and $7.73\%$.
Error bars give $95\%$ Wilson intervals. Dashed lines and bands show the thresholds and $95\%$ intervals from finite-size fits for $d\ge 7$.}
	\label{fig:css_surface_thresholds}
\end{figure}

The native circuit raises the per-gate threshold in both planar codes [Fig.~\ref{fig:css_surface_thresholds}]. To interpret this gain, we first examine how a single fault propagates during syndrome extraction~\cite{old2025,pecorari2025}. In our collinear layout a single $\CZZ$ fault can flip two data qubits along a check axis. If these sites lie along a logical string, such a flip can advance the string by two sites. We therefore check which two-target flips can escape detection.

Both memories use the unrotated planar layout of Fig.~\ref{fig:css_surface_scheme}(a,b), where each bulk ancilla $A$ couples to a horizontal data pair $(D_1,D_2)$ and a vertical pair $(D_3,D_4)$. Each syndrome-extraction round prepares $A$ in $|+\rangle$ and measures it in the $X$ basis, addressing the four neighbors individually in the $\CZ$ circuit and pairwise via two $A$-controlled gates in the native $\CZZ$ circuit [Fig.~\ref{fig:css_surface_scheme}(c,d)]. The entangling gates directly realize $Z$-coupling links, whereas bracketing a data qubit with opening and closing Hadamards converts the interaction into an $X$-coupling link. A CSS $Z$ check leaves all four links as $Z$ couplings, a CSS $X$ check applies Hadamard pairs to all four data qubits, and an XZZX check applies them only to $(D_1,D_2)$. Site-resolved erasure detection acts on the participating qubits immediately after each entangling gate, before any closing Hadamards.

\begin{figure*}[tp]
\centering
\includegraphics[width=\textwidth]{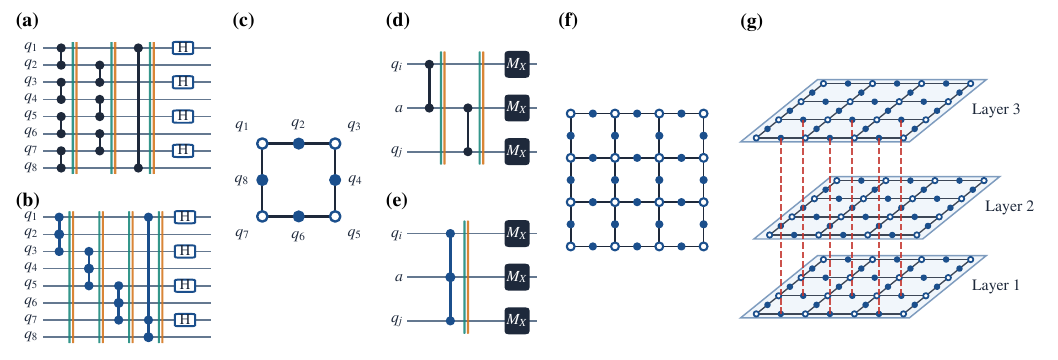}
\caption{Hybrid-fusion construction of the periodic XZZX cluster-state memory.
(a--c) Eight-qubit ring prepared with eight $\CZ$ or four collinear $\CZZ$ gates. Gate columns show connectivity. We use sequential order except in the two-layer schedule for per-layer faults and the scheduling tests (Appendix~\ref{app:schedules_decoding}). The colored bars denote erasure checks on the participating atoms. We accept a ring only if no atom is flagged.
(d,e) Vertex fusion of two ring corners through an ancilla, using two $\CZ$ gates or one $\CZZ$ gate, followed by $X$ measurements and Pauli feedforward.
(f,g) Two-dimensional layer assembled from fused rings and connected to neighboring layers by $\CZ$ links.}
\label{fig:cluster_scheme}
\end{figure*}

In the four-level model an unflagged bit flip on both targets requires two decays back into the qubit manifold. Table~\ref{tab:fault_distance} compares the minimum number $w$ of faulty gates producing an undetected logical error for different allowed sets of Pauli strings. Restricting $\CZZ$ faults to the dominant unflagged faults gives $w=3$ and $5$ at $d=3$ and $5$, and $w\geq4$ at $d=7$. These bounds apply only to the specified fault sets and finite circuits, with three, two, and two extraction rounds, respectively. The threshold simulations use the full channel, including rare two-target flips, over $d$ rounds.

For either gate set, the threshold difference between CSS and XZZX in Fig.~\ref{fig:css_surface_thresholds} arises from dephasing between rounds. In its absence, local Hadamards on the odd--odd data sublattice map one extraction circuit to the other, including preparation and readout. The two codes then give identical failure counts on matched fault samples (Appendix~\ref{app:schedules_decoding}). Physical $Z$ dephasing between rounds breaks this equivalence. The XZZX checks confine the resulting errors to rows~\cite{bonilla2021,sahay2023}, giving higher thresholds for both gate sets. Depolarizing gate faults at the same round dephasing weaken the net bias and narrow this gap (Appendix~\ref{app:fit_methods}).

\subsection{Hybrid-Fusion XZZX Cluster-State Memory}
\label{sec:cluster}

Hybrid fusion builds an XZZX cluster from small resource states that can be screened for erasures before assembly~\cite{sahay2023,claes2023}. Native $\CZZ$ gates reduce the number of entangling operations in both ring preparation and corner fusion. The two replacements act at different stages of the memory construction, allowing us to test how each affects ring acceptance and logical failure.

Figure~\ref{fig:cluster_scheme} shows the two stages. The circuit first prepares eight-qubit rings and accepts only those with no detected erasure. It then assembles the accepted rings by fusing adjacent corners through an ancilla. In the native $\CZZ$ circuit, one $\CZZ$ gate replaces a pair of $\CZ$ gates in each preparation or fusion operation where the two gates share a control. Deterministic $\CZ$ links connect neighboring layers in both implementations, with periodic lattice schedules and cluster fault-distance checks detailed in Appendix~\ref{app:schedules_decoding}. Unlike Ref.~\cite{sahay2023}, which switches fusion measurement bases adaptively upon detected erasures, both circuits here use fixed measurement bases. We record the flagged sites and compare how different decoders use this information.

\begin{table*}[t]
\caption{Per-gate thresholds $p_{\mathrm{th}}$ from finite-size scaling and finite-size break-even ratios $\rho_*$ at fixed $p_{\CZ}$ ($2.5\%$ for CSS, $3.0\%$ for planar XZZX, and $2.4\%$ for the cluster). The planar codes use site-resolved decoding. Both cluster rows use gate-pooled decoding for $\CZ$ and differ only in how flagged $\CZZ$ fusions are decoded. Brackets give $95\%$ intervals (Appendix~\ref{app:fit_methods}).}
\label{tab:common_scale}
\footnotesize
\setlength{\tabcolsep}{8pt}
\begin{ruledtabular}
\begin{tabular}{lcccc}
Architecture & $p_{\mathrm{th}}^{\CZ}$ (\%) & $p_{\mathrm{th}}^{\CZZ}$ (\%) & $\rho_*$ ($d\!=\!7$, $L\!=\!6$) & $\rho_*$ ($d\!=\!9$, $L\!=\!8$) \\
\hline
Standard CSS surface code & $3.98\,[3.93,4.04]$ & $5.44\,[5.34,5.58]$ & $1.44\,[1.31,1.57]$ & $1.48\,[1.32,1.76]$ \\
Planar XZZX surface code & $5.38\,[5.32,5.44]$ & $7.73\,[7.65,7.83]$ & $1.48\,[1.36,1.59]$ & $1.48\,[1.34,1.61]$ \\
Hybrid-fusion cluster (gate-pooled) & $3.77\,[3.72,3.81]$ & $5.06\,[5.00,5.12]$ & $1.93\,[1.83,2.04]$ & $1.91\,[1.77,2.07]$ \\
Hybrid-fusion cluster (skip-edge) & $3.77\,[3.72,3.81]$ & $5.09\,[5.04,5.15]$ & $1.95\,[1.84,2.06]$ & $1.99\,[1.84,2.19]$ \\
\end{tabular}
\end{ruledtabular}
\end{table*}

\begin{figure}[tp]
\centering
\includegraphics[width=\linewidth]{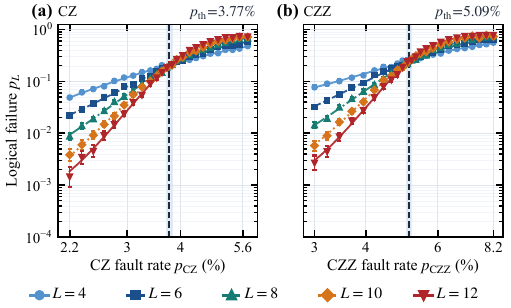}
\caption{Threshold scans for the hybrid-fusion XZZX cluster ($L=4,6,\ldots,12$).
(a) The $\CZ$ circuit has threshold $3.77\%$ with gate pooling.
(b) The native circuit reaches $5.09\%$ with correlation-aware skip-edge decoding ($5.06\%$ with gate pooling).
Error bars give $95\%$ Wilson intervals. Dashed lines and bands mark thresholds and $95\%$ intervals from finite-size fits for $L\ge 6$.}
\label{fig:cluster}
\end{figure}

In the per-gate threshold scans of Fig.~\ref{fig:cluster}, native $\CZZ$ gates raise the cluster threshold from $3.77\%$ to $5.06\%$ under gate-pooled decoding. Ring post-selection filters out flagged erasures before assembly and sets the ring-acceptance rate. Only unflagged ring faults enter the assembled cluster alongside corner-fusion and interlayer gate faults.

At each corner fusion, the ancilla $c$ [labeled $a$ in Fig.~\ref{fig:cluster_scheme}(d,e)] starts in $|+\rangle$ and couples to corners $i$ and $j$ through $U=\CZ_{c,i}\CZ_{c,j}$. Measuring $X_c$ implements a $Z_iZ_j$ measurement on the corners, since
\begin{equation}
 {}_c\langle m_c|U|+\rangle_c=\frac{I+m_c Z_i Z_j}{2},\qquad m_c=\pm1,
 \label{eq:fusion_measurement}
\end{equation}
where $|m_c\rangle$ is the $X_c$ eigenstate with eigenvalue $m_c$. The outcome $m_c$ defines an interlayer edge in the matching graph.

The corner $X$ outcomes $m_i,m_j=\pm1$ determine the Pauli-frame correction
\begin{equation}
 C_{\mathrm{ff}}=(Z_{i-1}Z_{i+1})^{(1-m_i m_j)/2}.
 \label{eq:ring_feedforward}
\end{equation}
After the Hadamard on corner $i$, the ring has stabilizer $Z_iZ_{i-1}Z_{i+1}$. Thus $Z_i$ acts on the ideal ring as $Z_{i-1}Z_{i+1}$ on its two adjacent edges ($q_8$ and $q_2$ for $i=q_1$ in Fig.~\ref{fig:cluster_scheme}(c)). A single corner $Z$ flips $m_i m_j$, whereas $Z_iZ_j$ preserves it.

Consider a fusion $\CZZ$ gate that flags only the control. Let $F_i$ indicate a $Y$ or $Z$ error on corner $i$, with $q_i=\Pr(F_i=1\mid a=\{c\})$. Writing $\Delta_Z$ for the conditional covariance of $F_1$ and $F_2$ [Eq.~\eqref{eq:app_phase_correlation}], we obtain
\begin{equation}
 q_{\mathrm{odd}}=q_1+q_2-2q_1q_2-2\Delta_Z .
 \label{eq:odd_corner}
\end{equation}
For the baseline pulse, $\Delta_Z=0.0844$. The positive correlation lowers the probability of reversing the parity from $50.0\%$ for independent errors with the same marginals to $33.1\%$.

Both decoders use the measured parity for feedforward. Gate pooling assigns zero weight to all three edges associated with a flagged fusion. For a control-only flag, the skip-edge decoder sets the ancilla edge weight to zero, retains both neighboring edge weights, and adds a skip edge with weight $\ln[(1-q_{\mathrm{odd}})/q_{\mathrm{odd}}]$ (Appendix~\ref{app:schedules_decoding}). The threshold changes only from $5.06\%$ to $5.09\%$, within the fit uncertainties. For a flagged $\CZ$ fusion gate, the marginal probabilities of reversing the ancilla outcome and corner parity are both close to $1/2$, so we use gate pooling (Appendix~\ref{app:erasure_reduction}).

\begin{figure*}[tp]
	\centering
	\includegraphics[width=\textwidth]{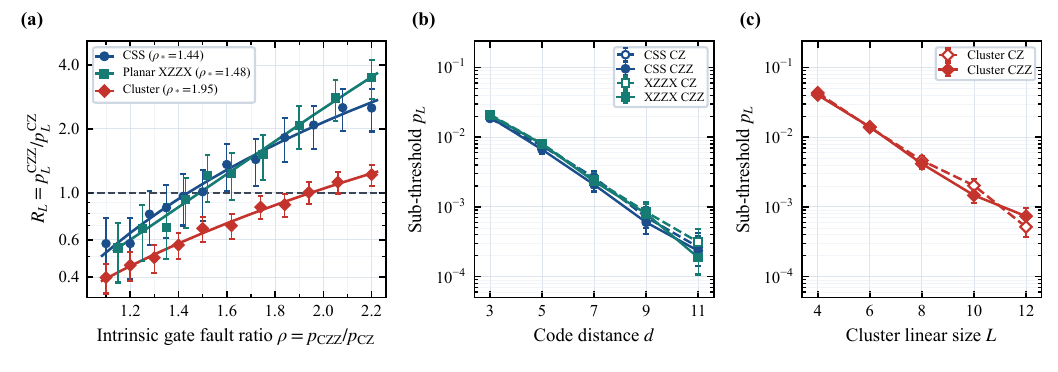}
	\caption{Subthreshold break-even ratios and size dependence.
(a) Logical failure ratio $R_L=p_L^{\CZZ}/p_L^{\CZ}$ versus $\rho=p_{\CZZ}/p_{\CZ}$ at $d=7$ for CSS ($p_{\CZ}=2.5\%$) and planar XZZX ($3.0\%$), and $L=6$ for the cluster ($2.4\%$) with skip-edge decoding of $\CZZ$ fusions. The dashed line marks equal failure probabilities, $R_L=1$. The legend gives local maximum-likelihood estimates of $\rho_*$ (Table~\ref{tab:common_scale}). Solid curves are quadratic fits in $\ln\rho$ over the full scans.
(b,c) Size scans at lower reference probabilities, with $(p_{\CZ},\rho)$ fixed at $(2.1\%,1.44)$ for CSS, $(2.5\%,1.48)$ for planar XZZX, and $(2.0\%,1.95)$ for the cluster (Appendix~\ref{app:fit_methods}). All panels use $p_{Z,\mathrm{idle}}=0.5\,p_{\CZ}$.
Error bars show $95\%$ confidence intervals.}
	\label{fig:breakeven_scaling}
\end{figure*}

\subsection{Architecture-Dependent Break-Even and Erasure Decoding}
\label{sec:breakeven_correlations}

The native circuits raise the per-gate threshold by $37\%$ in CSS, $44\%$ in planar XZZX, and $35\%$ in the cluster with skip-edge decoding (Table~\ref{tab:common_scale}). To determine how much extra noise a $\CZZ$ gate can tolerate below threshold, we vary $p_{\CZZ}$ alone.

A simple estimate equates the probability of a fault in one $\CZZ$ gate to that of at least one fault in two independent $\CZ$ gates,
\begin{equation}
  \rho_{\mathrm{count}}=\frac{1-(1-p_{\CZ})^2}{p_{\CZ}}=2-p_{\CZ}.
  \label{eq:pair_count}
\end{equation}
For $p_{\CZ}=2.4\%$, this gives $\rho_{\mathrm{count}}=1.976$. The estimate treats all faults alike and ignores both propagation and the erasure record.

To locate the logical crossing, we use the ratio $R_L=p_L^{\CZZ}/p_L^{\CZ}$. The native circuit is favored when $R_L<1$, and $R_L(\rho_*)=1$ defines break-even. Both planar codes break even near $\rho_*=1.5$, well below the counting estimate [Fig.~\ref{fig:breakeven_scaling}(a) and Table~\ref{tab:common_scale}]. For the cluster, $\rho_*$ ranges from $1.95$ to $1.99$ with skip-edge decoding and from $1.91$ to $1.93$ with gate pooling.

For the cluster with skip-edge decoding, the threshold ratio is $1.35$, whereas the finite-size break-even ratio is close to $2$. In the threshold scan, round dephasing and the fault probability of unreplaced $\CZ$ gates increase with $p_{\CZZ}$. Both stay fixed in the break-even scan. Within each memory, the intervals for $\rho_*$ overlap across the reference probabilities tested (Appendix~\ref{app:fit_methods}). At lower $p_{\CZ}$ and the fixed ratios in Fig.~\ref{fig:breakeven_scaling}(b,c), $p_L$ decreases with size for both circuits.

\begin{figure*}[t]
	\centering
	\includegraphics[width=\textwidth]{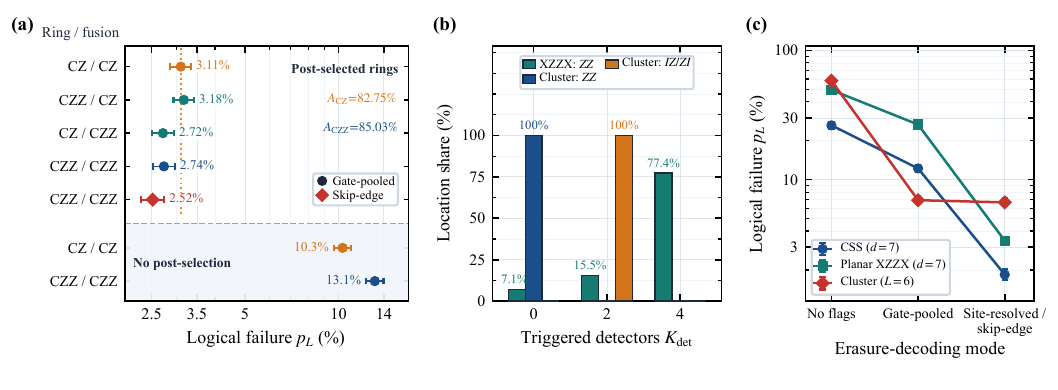}
	\caption{Ring screening, detector responses, and the use of erasure records.
(a) Failure probabilities for the indicated ring and fusion gates at $L=6$, $p_{\CZ}=2.4\%$, $\rho=1.70$, and $p_{Z,\mathrm{idle}}=1.2\%$, with and without ring screening. Circles denote gate pooling and the diamond denotes skip-edge decoding. The dotted line marks the screened all-$\CZ$ result. $A_{\CZ}$ and $A_{\CZZ}$ are single-attempt ring acceptance probabilities. Error bars give $95\%$ Wilson intervals.
(b) Fraction of $\CZZ$ locations where the indicated target error flips $K_{\mathrm{det}}$ detectors after a control-only flag [Fig.~\ref{fig:erasure_conditioned_structure}(b)]. We test $ZZ$ in planar XZZX ($d=7$) and $ZZ$ and $IZ/ZI$ at cluster fusions ($L=6$).
(c) Native circuits at $p\simeq0.7\,p_{\mathrm{th}}^{\CZZ}$ for each memory. In \emph{No flags}, the decoder receives no erasure record. \emph{Gate-pooled} uses gate-level flags. The last setting uses site-resolved planar decoding or skip-edge cluster decoding.}
	\label{fig:decoding_overheads}
\end{figure*}

To distinguish preparation yield from logical reliability, we vary the gates in each cluster stage separately at \mbox{$L=6$}, $p_{\CZ}=2.4\%$, and $\rho=1.70$ [Fig.~\ref{fig:decoding_overheads}(a)]. For independent faults with a common erasure fraction $R_e\simeq97.4\%$, the single-attempt probabilities of accepting a ring are
\begin{equation}
	A_{\CZ}=(1-p_{\CZ}R_e)^8,\qquad
	A_{\CZZ}=(1-\rho p_{\CZ}R_e)^4.
	\label{eq:ring_acceptance}
\end{equation}
Equal acceptance occurs at $\rho_{\mathrm{acc}}=2-p_{\CZ}R_e\simeq1.977$. This criterion compares the mean numbers of attempts per accepted ring. Logical break-even also depends on the faults that reach the assembled cluster and on how they are decoded.

At $\rho=1.70$ with the gate-specific $R_e$ of Table~\ref{tab:gate_comparison}, replacing only the ring gates raises acceptance from $82.75\%$ to $85.03\%$, while $p_L$ changes from $3.11\%$ to $3.18\%$, within statistical uncertainty. Replacing only the fusion gates lowers $p_L$ to $2.72\%$. Replacing both stages gives $2.74\%$ with the same gate-pooled decoder. Here the gain in yield comes from ring preparation and most of the reduction in $p_L$ comes from fusion.

Removing ring screening reverses the ordering at this point. With gate pooling, $p_L$ rises to $10.3\%$ for the all-$\CZ$ circuit and $13.1\%$ for the native circuit. Screening rejects both single- and multi-atom erasures, so this test measures their combined effect. With screening in place, switching to skip-edge decoding on the same native shots reduces $p_L$ from $2.74\%$ to $2.52\%$ (Appendix~\ref{app:fit_methods}).

Figure~\ref{fig:decoding_overheads}(b) shows how the same $ZZ$ error affects planar checks and cluster fusions differently. In planar XZZX it most often flips four detectors, a response that we represent by two graph edges. In $d=7$ planar XZZX, varying the joint fault distribution at fixed marginals changes the observed $p_L$ by at most $0.029$ percentage points in the tests of Appendix~\ref{app:fit_methods}. At fusion, $ZZ$ triggers no detectors through the corner parity and $IZ$ or $ZI$ triggers two.

To isolate the effect of the correlation, we independently reconstructed the baseline channels and generated paired samples at the operating point of Fig.~\ref{fig:decoding_overheads}(a) (Appendix~\ref{app:pairedcontrols}). We replaced the joint Pauli distribution of the surviving corners by the product of its marginals only in $\CZZ$ fusions with a control-only flag. With this substitution, $p_L$ changed by $-0.004$ percentage points with gate pooling ($95\%$ interval $[-0.013,0.005]$). With the original skip-edge weights held fixed, the increase was $0.066$ percentage points $[0.047,0.085]$. When we also updated the skip-edge weight for the product distribution, we found an increase of $0.085$ percentage points $[0.057,0.113]$ relative to the correlated channel. At this operating point the correlation lowers $p_L$ with skip-edge decoding. Its effect under gate pooling remains unresolved.

Figure~\ref{fig:decoding_overheads}(c) compares how decoders use flags at about $70\%$ of each native threshold. For the cluster, $p_L$ is $6.93\%$ with gate pooling and $6.67\%$ with skip-edge decoding. In the planar codes, assigning zero weight to both data-target edges whenever a gate is flagged creates two-step paths of zero weight even if only one atom leaked. Using the flagged sites to assign conditional edge weights substantially lowers $p_L$ relative to this rule.

\section{Gate Compression under Intrinsic and Auxiliary Noise}
\label{sec:hardware_phase}

\subsection{Logical Performance of the Reconstructed Gate Channels}
\label{sec:pulse_test}

Both intrinsic ratios in Table~\ref{tab:gate_comparison} exceed the reference crossings in Table~\ref{tab:common_scale}. The latter were fitted at much higher $\CZ$ fault probabilities. We therefore simulate both pulse channels directly at the decay-limited $^{171}\mathrm{Yb}$ reference point with $p_{\CZ}=5.4234\times10^{-4}$ and fixed round dephasing $p_{Z,\mathrm{idle}}=5\times10^{-4}$~\cite{ma2023,norcia2023}. Here $p_{Z,\mathrm{idle}}/p_{\CZ}\simeq0.92$, compared with $0.5$ in Sec.~\ref{sec:results}.

Shortening the $\CZZ$ pulse lowers its total fault probability by $49\%$. The probability of flagging multiple atoms per gate falls from $6.77\times10^{-4}$ to $5.21\times10^{-4}$, even as the share of faults with multiple flags rises from $22.3\%$ to $33.9\%$. For a control-only erasure, $q_{\mathrm{odd}}$ falls from $0.331$ to $0.238$.

Without auxiliary faults, shortening the $\CZZ$ pulse reduces $R_L$ from $3.12\,[2.68,3.64]$ to $1.42\,[1.19,1.69]$ in $d=3$ planar XZZX and from $1.52\,[1.31,1.76]$ to $1.04\,[0.89,1.23]$ in the $L=4$ cluster (Table~\ref{tab:supplementary_checks}). The short-pulse circuit still fails more often than the $\CZ$ circuit in planar XZZX. In the cluster the two circuits are consistent with break-even.

In an independent reconstruction of the $L=4$ cluster, we held the decoder fixed and omitted auxiliary faults (Table~\ref{tab:composition_control} and Appendix~\ref{app:pairedcontrols}). Lowering only $p_{\CZZ}$ to the short-pulse value reduced $p_L$ by about $35\%$ relative to the reconstructed $\CZZ$ baseline. At the baseline rate, a synthetic distribution matching the short pulse's erasure fraction, multiple-flag share, and $q_{\mathrm{odd}}$ reduced $p_L$ by about $9\%$ relative to the same baseline. The direct comparison in Table~\ref{tab:supplementary_checks} uses the full channel and decoder weights for each pulse.

\subsection{Estimating the Cost of Auxiliary Operations}
\label{sec:aux_est}

\begin{figure}[tp]
	\centering
	\includegraphics[width=\linewidth]{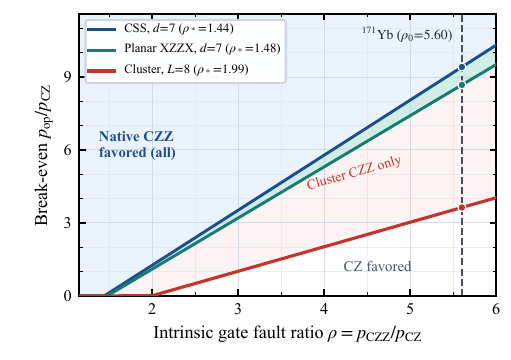}
\caption{First-order estimates for per-gate auxiliary faults. The curves give the break-even $p_{\mathrm{op}}/p_{\CZ}$ in Eq.~\eqref{eq:per_gate_crossover}, using the central $\rho_*$ estimates for $d=7$ CSS and planar XZZX and the $L=8$ cluster (Table~\ref{tab:common_scale}). Shading indicates where this estimate favors the native circuit in the cluster alone (red), also in planar XZZX (teal), or in all three memories (blue). The fitted planar intervals overlap, so the narrow region between the planar lines is only indicative. Circles mark the estimates at the baseline ratio $\rho_0=5.60$. The smaller circuits in Fig.~\ref{fig:hardware_overheads} provide a separate test of this scale.}
	\label{fig:hardware_phase}
\end{figure}

Replacing two $\CZ$ gates by one $\CZZ$ can remove intermediate transport, addressing, or erasure detection. Reported errors range from about $10^{-3}$ for coherent transport and imaging protection~\cite{bluvstein2022,bluvstein2024,norcia2023} to the percent scale for multistep transport and reinitialization~\cite{zhang2026,lis2023}. The experiments differ in both the operations tested and the detection efficiencies. We use the reported rates to guide our choice of $p_{\mathrm{op}}$.

\begin{figure*}[tp]
	\centering
	\includegraphics[width=\textwidth]{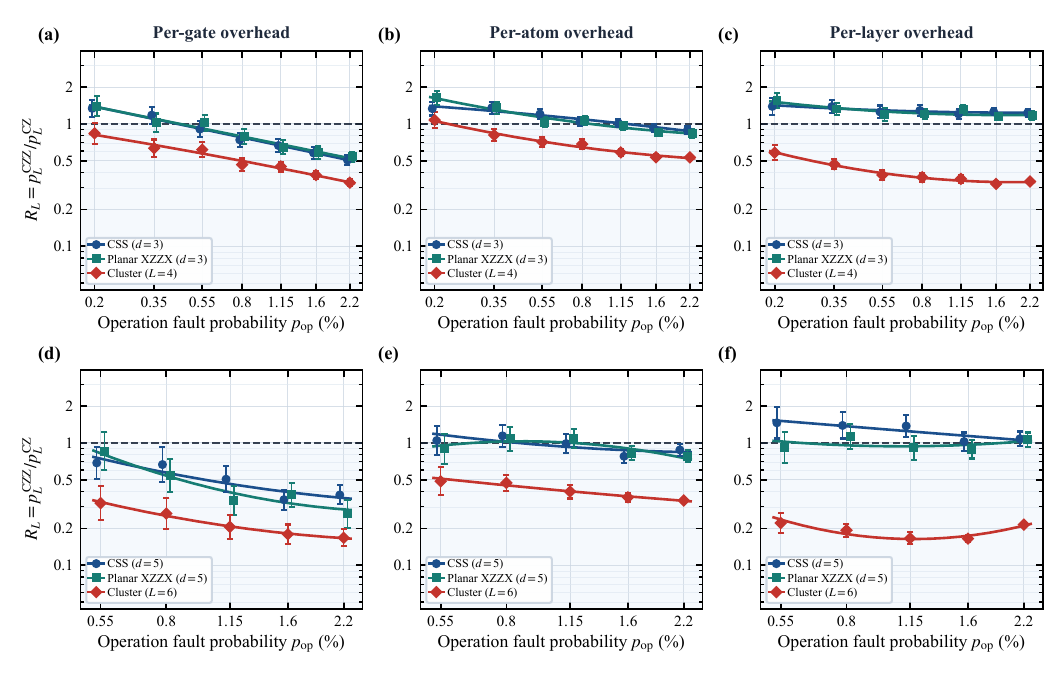}
	\caption{Simulated logical failure ratio $R_L=p_L^{\CZZ}/p_L^{\CZ}$ versus auxiliary fault probability $p_{\mathrm{op}}$ using the decay-limited $^{171}\mathrm{Yb}$ reference channels ($\rho_0=5.60$, $\eta_{\mathrm{op}}=0.95$), with phase-biased heralded resets and fixed round dephasing $p_{Z,\mathrm{idle}}=5\times10^{-4}$. From left to right, $p_{\mathrm{op}}$ applies once per gate, once per participating atom, or once per live atom per layer.
(a--c) Scans over $p_{\mathrm{op}}\in[0.20\%,2.20\%]$ for the $d=3$ standard CSS surface code, $d=3$ planar XZZX surface code, and $L=4$ hybrid-fusion XZZX cluster-state memory.
(d--f) Larger-size scans over $p_{\mathrm{op}}\in[0.55\%,2.20\%]$ for $d=5$ and $L=6$.
Points combine direct and importance-sampling estimates. Solid curves show regularized weighted least-squares quadratic fits on the log-ratio scale (Appendix~\ref{app:fit_methods}), horizontal dashed lines mark equal logical failure, shaded regions indicate $R_L<1$, and error bars give pointwise $95\%$ confidence intervals.}
	\label{fig:hardware_overheads}
\end{figure*}

We assign an auxiliary fault probability $p_{\mathrm{op}}$ per gate, per participating atom, or per live atom per layer. This probability can exceed $p_{\CZ}$ or $p_{\CZZ}$, which count only intrinsic faults in decay-limited gates. Using a measured gate error that already includes the same auxiliary step would double count its contribution.

Conditional on an auxiliary fault, our baseline model assigns probability $\eta_{\mathrm{op}}=0.95$ to a heralded phase-biased reset and otherwise samples $X$, $Y$, or $Z$ uniformly. The auxiliary heralding probability $\eta_{\mathrm{op}}$ is independent of the intrinsic erasure fraction $R_e$. We scan $p_{\mathrm{op}}$ from $0.20\%$ to $2.20\%$ and sample smaller values near break-even.

We compare $p_L$ per shot at fixed round dephasing. Auxiliary faults occur only during the entangling stages. Ancilla preparation, syndrome readout, and routine mid-circuit reset in the planar codes are ideal. In the cluster we condition on successful ring preparation and account for the mean number of attempts per accepted ring separately (Appendix~\ref{app:fit_methods}).

Consider first local reconfiguration or ancilla-assisted leakage detection~\cite{chow2024} after every gate. With probability $p_{\mathrm{op}}$ one uniformly chosen participant experiences an auxiliary fault. Each replaced pair then saves one such opportunity. To first order in the two fault probabilities, the ratio of total fault probabilities per gate is $(\rho p_{\CZ}+p_{\mathrm{op}})/(p_{\CZ}+p_{\mathrm{op}})$. If intrinsic and auxiliary faults have comparable logical costs, equating this ratio to $\rho_*$ gives
\begin{equation}
  \frac{p_{\mathrm{op}}}{p_{\CZ}}\simeq\frac{\rho-\rho_*}{\rho_*-1}.
  \label{eq:per_gate_crossover}
\end{equation}
For $\rho>\rho_*>1$ this estimate favors $\CZZ$ above the line and $\CZ$ below it. For $\rho<\rho_*$, it favors $\CZZ$ even at zero overhead. At $\rho_0=5.60$, Fig.~\ref{fig:hardware_phase} gives estimates of $p_{\mathrm{op}}\simeq0.20\%$ for the cluster, $0.47\%$ for planar XZZX, and $0.51\%$ for CSS. For the cluster, substituting the endpoints of the $L=8$ interval for $\rho_*$ in Eq.~\eqref{eq:per_gate_crossover} gives $0.155\%$--$0.243\%$. The estimate also depends on size and background noise. Figure~\ref{fig:hardware_overheads} tests this estimate in smaller circuits with faults sampled at individual locations.

\begin{figure*}[t]
\centering
\includegraphics[width=\textwidth]{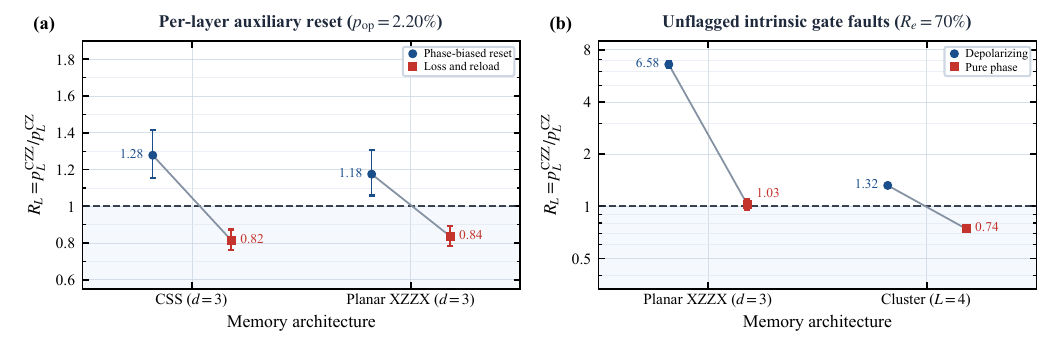}
\caption{Changing the auxiliary reset channel (a) or the unflagged intrinsic error distribution (b). We plot $R_L=p_L^{\CZZ}/p_L^{\CZ}$ at the $^{171}\mathrm{Yb}$ baseline ($\rho_0=5.60$, $\eta_{\mathrm{op}}=0.95$). (a) Phase-biased reset versus state-independent atom loss and reload in the two planar codes at fixed per-layer $p_{\mathrm{op}}=2.20\%$ (Fig.~\ref{fig:hardware_reset_channel}). (b) Depolarizing versus pure-phase errors at fixed intrinsic erasure fraction $R_e=70\%$. We transfer part of the erasure probability of each gate to unflagged errors distributed uniformly over all nonidentity Pauli strings or over nonidentity pure-$Z$ strings, respectively. Both models use the same gate fault probabilities, phase-biased resets, and per-gate $p_{\mathrm{op}}=1.15\%$ (Table~\ref{tab:supplementary_checks}). The vertical scale is linear in (a) and logarithmic in (b). Error bars give $95\%$ confidence intervals, and dashed lines mark equal logical failure. Gray lines join the estimates for each memory. Shading marks $R_L<1$.}
\label{fig:prop_controls}
\end{figure*}

\subsection{Faults per Gate, per Atom, and per Layer}
\label{sec:aux_scans}

Each bulk planar check replaces four $\CZ$ gates by two $\CZZ$ gates, but a boundary check retains one $\CZ$. Per round, the reference patch uses $4(d-1)(2d-1)$ two-qubit gates. The native patch uses $4(d-1)^2$ three-qubit gates and $4(d-1)$ two-qubit gates. At $d=3$ this reduces the gate count from $40$ to $24$ and the number of atom participations from $80$ to $64$, while both circuits still require four entangling layers.

With one auxiliary operation per gate, $R_L$ generally decreases as $p_{\mathrm{op}}$ increases [Figs.~\ref{fig:hardware_overheads}(a) and~\ref{fig:hardware_overheads}(d)]. The cluster reaches break-even at lower overhead than the planar codes. For the baseline pulse in the $L=4$ cluster, the point estimates cross unity between $0.10\%$ and $0.20\%$. The first sampled point with a $95\%$ interval entirely below unity is $0.35\%$.

For the shorter pulse, the cluster intervals include unity at both zero and $0.02\%$ overhead, and $R_L=0.72\,[0.60,0.87]$ at $0.05\%$. In $d=3$ planar XZZX the corresponding short-pulse ratio is $1.04\,[0.92,1.19]$ at $0.15\%$ and $0.79\,[0.71,0.89]$ at $0.25\%$ (Table~\ref{tab:supplementary_checks}).

With ideal entangling gates and the same auxiliary faults and round dephasing, the native circuits have lower $p_L$ throughout the per-gate scan in all three memories (Fig.~\ref{fig:hardware_aux_only}). Removing intrinsic faults changes both the frequency and the types of errors that propagate through the circuit.

In the per-atom model, each participating atom independently incurs a fault with probability $p_{\mathrm{op}}$, as can occur during tweezer handoffs or local addressing~\cite{graham2022,lis2023,zhang2026}. A replaced pair now saves one of four participations. The two targets each participate once in either circuit, while the shared ancilla participates once instead of twice. For dominant auxiliary noise the first-order ratio $(\rho p_{\CZ}+3p_{\mathrm{op}})/(p_{\CZ}+2p_{\mathrm{op}})$ approaches $3/2$. This limit lies inside both planar confidence intervals for $\rho_*$ and below the cluster interval. The planar point estimates alone would predict no crossover under this counting rule [Eq.~\eqref{eq:phase_boundary_atom}].

In Fig.~\ref{fig:hardware_overheads}(b), the per-atom failure ratio for the $L=4$ cluster is consistent with unity at $p_{\mathrm{op}}=0.20\%$. Its pointwise $95\%$ intervals lie below unity at every sampled value from $0.35\%$ onward. For $L=6$ all intervals lie below unity over the sampled range $0.55\%$--$2.20\%$ [Fig.~\ref{fig:hardware_overheads}(e)]. At $2.20\%$ the $d=5$ planar ratios also fall below unity, reaching $0.88$ in CSS and $0.78$ in XZZX. The operation removed from the shared ancilla may carry a larger logical cost than an operation on a target. The counting estimate treats them equally.

Under both per-gate and per-atom overheads, the logical cost of each auxiliary operation depends on the fraction of auxiliary faults that are heralded. Lowering $\eta_{\mathrm{op}}$ raises the absolute failure probability $p_L$ of both circuits but can lower $R_L$ [see, e.g., Figs.~\ref{fig:hardware_eta_sensitivity}(n,q)]. The auxiliary operations removed by compression would otherwise introduce more unflagged errors, which the decoder cannot locate directly. In the cluster, unflagged ring-preparation faults escape post-selection and limit this gain at large auxiliary overhead.

Collective transport or imaging can affect the whole array~\cite{bluvstein2022,bluvstein2024,norcia2023}. In the per-layer model each live atom, including an idle one, independently incurs a fault with probability $p_{\mathrm{op}}$ after every entangling layer. With phase-biased resets the planar ratios stay near or above unity [Figs.~\ref{fig:hardware_overheads}(c) and~\ref{fig:hardware_overheads}(f)]. In the cluster, corner fusion takes one layer instead of two, saving one exposure for every live atom. At $L=6$ and $p_{\mathrm{op}}=2.20\%$, $p_L$ falls from $37.0\%$ to $7.94\%$ but remains substantial.

\subsection{Error Propagation and Unflagged Fault Structure}
\label{sec:aux_structure}

At fixed planar depth, replacing phase-biased resets by state-independent loss and reload reverses the ordering of the circuits [Fig.~\ref{fig:prop_controls}(a)]. At $d=3$ and $p_{\mathrm{op}}=2.20\%$ per layer, $R_L$ changes from $1.28$ to $0.82$ in CSS and from $1.18$ to $0.84$ in XZZX. Both circuits fail more often under loss and reload, with a larger increase for $\CZ$ (Fig.~\ref{fig:hardware_reset_channel}).

Figure~\ref{fig:prop_controls}(a) changes the reset channel at all sites. A reset on the shared ancilla between two $\CZ$ gates illustrates one possible propagation path. After twirling, a phase-biased reset gives $I_a$ or $Z_a$, both of which commute with $\CZ$. Loss and reload give $X_a$ or $Y_a$ with total probability $1/2$. Either propagates a phase flip to the next target, as in $\CZ_{a,t}X_a\CZ_{a,t}^{\dagger}=X_a Z_t$. A shared pulse removes the intervening reset.

Unflagged faults inside a shared pulse can act on both targets directly. In Fig.~\ref{fig:prop_controls}(b) we fix the intrinsic fault probabilities, $R_e=70\%$, and per-gate $p_{\mathrm{op}}=1.15\%$. Replacing the added depolarizing component by pure phase errors changes $R_L$ from $6.58$ to $1.03\,[0.95,1.11]$ in planar XZZX and from $1.32$ to $0.74\,[0.71,0.77]$ in the cluster. The depolarizing component gives appreciable weight to two-target bit flips that can shorten undetected logical fault paths in the finite circuits of Table~\ref{tab:fault_distance}. Pure phase errors add no such flips, and paired $Z$ errors at fusion leave the corner parity unchanged. Both models restrict unflagged errors to the computational subspace and exclude persistent undetected leakage.

The cluster results in Fig.~\ref{fig:prop_controls}(b) use the sequential ring schedule. In a separate $L=4$ test at $R_e=90\%$ with a depolarizing complement and $p_{\mathrm{op}}=0.55\%$ per gate, grouping ring and interlayer gates into parallel layers raised $R_L$ from $1.49$ to $2.00$ (Appendix~\ref{app:schedules_decoding}).

\section{Discussion and Conclusion}
\label{sec:conclusion}

Replacing eligible pairs of $\CZ$ gates with native $\CZZ$ gates raises the per-gate thresholds of the three memories by $35$--$44\%$. Below threshold, the relative gate quality required for a logical advantage depends more strongly on the circuit. At the reference points, the planar codes tolerate a $\CZZ$ fault probability about $1.5$ times that of $\CZ$, while the cluster tolerates nearly twice as much. In the cluster, replacing the ring gates improves preparation yield at the operating point of Fig.~\ref{fig:decoding_overheads}(a), while replacing the fusion gates accounts for most of the reduction in logical failure. At fusion, correlated phase flips can cancel in the measured parity. Removing that correlation increases logical failure with skip-edge decoding at the point tested, but we resolve no change with gate pooling.

For the collinear pulses studied here, one $\CZZ$ incurs more Rydberg exposure than two $\CZ$ gates. Reoptimization lowers the intrinsic fault ratio from $5.60$ to $2.83$. Although multiple flags then account for a larger share of faults, they occur less often per gate. Without auxiliary faults, the $d=3$ planar XZZX memory still favors $\CZ$ over the shorter pulse. The $L=4$ cluster is consistent with break-even.

We compare logical failure probabilities per shot at fixed round dephasing. The baseline and shorter $\CZZ$ pulses last $2.10$ and $1.20$ times as long as the $\CZ$ pair, respectively. Their increased Rydberg exposure enters the intrinsic gate channels. If the longer pulses extend the memory cycle, additional idle dephasing would further penalize the native circuit. Figure~\ref{fig:gate_characterization}(d,e) illustrates the sensitivity of the baseline $\CZZ$ pulse to position fluctuations and crosstalk. A hardware comparison would require characterizing these errors and pulse imperfections for both gate sets and propagating them through the respective circuits.

Compression can still lower the logical failure probability by removing noisy auxiliary operations. Under per-atom noise, each replaced pair saves one operation on the shared ancilla. Under per-layer noise, the cluster saves one fusion layer, whereas both planar circuits retain four entangling layers. At unchanged depth, eliminating an intermediate reset can prevent an error from propagating to the next target. Even at fixed gate fault probabilities and erasure fraction, the Pauli distribution of unflagged errors can reverse the relative performance of the two circuits.

\section{Outlook}
\label{sec:outlook}

The native cluster circuit saves one fusion layer but can require more attempts to prepare each ring. A test at fixed storage time would compare the time saved at fusion with the cost of repeated preparation, including transport and reloading~\cite{chiu2025continuous,zhang2026assembly}. The corresponding noise model requires the measured loss detection efficiency~\cite{wang2026loss} and the joint distribution of flags and survivor errors for different input states.

In planar XZZX, a single $ZZ$ error on the targets often flips four detectors. To quantify the cost of splitting this event into two edges, we propose decoding the same syndrome and erasure records with two decoders, one using the present matching graph and the other retaining the joint event. For nonlocal checks~\cite{bravyi2024,xu2024,wu2026codes}, such a comparison could guide the choice of which ancilla interactions to combine during circuit optimization~\cite{zhang2026optimizer}.

\begin{acknowledgments}
We thank Yuqing Wang, Kunpeng Wang, and Yifei Wang for helpful discussions.
This work was supported by the Quantum Science and Technology-National Science and Technology Major Project (Grant No.~2025ZD0300400), the Zhejiang Provincial Applied Basic Research Program (Grant No.~2026C02A2005), and the National Natural Science Foundation of China (Grant Nos.~12522413 and 12474493).
\end{acknowledgments}

\section*{Data Availability}
The data and plotting scripts that support the findings of this study are openly available on Zenodo at \url{https://doi.org/10.5281/zenodo.25315939}. Custom simulation code is available from the corresponding author upon reasonable request.

\appendix

\section{Pulse Optimization, Duration Scan, and Matched \texorpdfstring{$\CZ$}{CZ} Reference}
\label{app:pulse_phase}
The baseline $\CZZ$ waveform in Fig.~\ref{fig:gate_characterization}(a) uses $100$ equal segments over the dimensionless duration $|\Omega|_{\max}T_{\CZZ}/2\pi=5.75$. At $|\Omega|_{\max}/2\pi=5.5\,\mathrm{MHz}$, all coherent and Lindblad propagations of this pulse use $T_{\CZZ}=(5.75/5.5)\,\mu\mathrm{s}\simeq1.04545\,\mu\mathrm{s}$. The amplitude follows a $\sin^2$ ramp over the first and last $0.10$ Rabi cycles, or $1.74\%$ of the pulse~\cite{jandura2022}. We optimize the drive phase and interatomic spacing $R$ using the objective
\begin{equation}
	\mathcal{L}
	= (1-F_{\mathrm{loc}})
	+ w_\Phi\,\overline{\Delta\Phi^2}
	+ w_{\mathrm{leak}}\,\overline{p}_{\mathrm{leak}},
	\label{eq:pulse_objective}
\end{equation}
where $(w_\Phi,w_{\mathrm{leak}})=(0.5,0.2)$. Let $W$ denote the computational block of the coherent propagator $U(T_{\CZZ})$, and let $Z_{\mathrm{loc}}$ denote a product of single-qubit $Z$ rotations up to a global phase. The average gate fidelity after local phase compensation is $F_{\mathrm{loc}}=(|\Tr(U_{\CZZ}^{\dagger} Z_{\mathrm{loc}}W)|^2+\Tr(W^\dagger W))/72$. The mean residual population outside the computational subspace is $\overline{p}_{\mathrm{leak}}=1-\Tr(W^\dagger W)/8$.

Writing $\theta_x=\arg\langle x|W|x\rangle$ in bit order $(c,t_1,t_2)$, we choose $Z_{\mathrm{loc}}$ to cancel the phases of $|100\rangle$, $|010\rangle$, and $|001\rangle$ relative to $|000\rangle$. The remaining conditional phases are
\begin{align}
	\Phi_{12}
	&=\theta_{110}-\theta_{100}-\theta_{010}+\theta_{000},
	\nonumber\\
	\Phi_{13}
	&=\theta_{101}-\theta_{100}-\theta_{001}+\theta_{000},
	\nonumber\\
	\Phi_{23}
	&=\theta_{011}-\theta_{010}-\theta_{001}+\theta_{000},
	\nonumber\\
	\Phi_{123}
	&=\theta_{111}-\theta_{110}-\theta_{101}-\theta_{011}
	\nonumber\\
	&\quad+\theta_{100}+\theta_{010}+\theta_{001}-\theta_{000}.
	\label{eq:app_nonlocal_phases}
\end{align}
Their mean squared deviations from $(\pi,\pi,0,0)$, evaluated modulo $2\pi$, give $\overline{\Delta\Phi^2}$. At $R=5.18235\,\mu\mathrm{m}$ the baseline pulse attains $1-F_{\mathrm{loc}}<10^{-8}$, with a maximum conditional phase error of $3.0\times10^{-6}\,\mathrm{rad}$.

For the duration scan, we interpolate $30$ uniformly spaced phase knots onto the $100$ segments. At each sampled $(T,R)$ we minimize $1-F_{\mathrm{loc}}$ by multistart L-BFGS-B with Gauss--Newton refinement, using solutions at neighboring durations as additional starting points. The initial grid covers $T=0.40$--$0.76\,\mu\mathrm{s}$ in $0.02\,\mu\mathrm{s}$ increments at $R=4.85$, $5.02$, $5.18235$, $5.38$, and $5.60\,\mu\mathrm{m}$. A finer grid resolves the rapid drop in coherent infidelity shown in Fig.~\ref{fig:gate_characterization}(c). At $T=0.56\,\mu\mathrm{s}$ and $R=4.85\,\mu\mathrm{m}$ we obtain $1-F_{\mathrm{loc}}=7.6\times10^{-7}$ and integrated Rydberg time $\tau=0.295\,\mu\mathrm{s}$. Dividing the first-order fault estimate $(1-F_{\mathrm{loc}})+\Gamma\tau$ by the matched $\CZ$ fault probability gives an estimated intrinsic fault ratio of $3.09$.

A separate search minimizes $(1-F_{\mathrm{loc}})+\Gamma\tau$ directly~\cite{jandura2023} at ten durations between $0.45$ and $1.045\,\mu\mathrm{s}$ and five spacings between $4.75$ and $5.38\,\mu\mathrm{m}$. Its lowest estimated fault probability occurs at $T=0.60\,\mu\mathrm{s}$ and $R=4.75\,\mu\mathrm{m}$, with $\tau=0.270\,\mu\mathrm{s}$. Four-level Lindblad propagation of this waveform gives $p_{\CZZ}=1.537\times10^{-3}$, $R_e=97.74\%$, and an intrinsic gate fault ratio of $2.83$.

The matched $\CZ$ gate uses the symmetric two-pulse protocol of Ref.~\cite{levine2019}. Its duration is $T_{\CZ}=2t_p$ and its Hamiltonian is
\begin{equation}
    \begin{aligned}
    H_{\CZ}(t)&=\tfrac{1}{2}\sum_{j=1}^{2}\left[\Omega(t)|1\rangle_j\langle r|+\mathrm{H.c.}\right]\\
    &\quad+\Delta(n_1+n_2)+V n_1 n_2 .
    \end{aligned}
	\label{eq:cz_ham}
\end{equation}
The amplitude $|\Omega|_{\max}$ is constant. The phase is zero for $0\le t<t_p$ and $-\xi$ for $t_p\le t\le 2t_p$. At $R=5.18235\,\mu\mathrm{m}$ we have $V/2\pi=258.1\,\mathrm{MHz}$. We set $\Delta/|\Omega|_{\max}=0.371543$, $\xi=3.889830\,\mathrm{rad}$, and $|\Omega|_{\max}t_p=4.305311$. This gives $T_{\CZ}=0.24917\,\mu\mathrm{s}$, $\tau=0.09582\,\mu\mathrm{s}$, and coherent infidelity below $10^{-8}$. At $\Gamma=5680\,\mathrm{s}^{-1}$ and $f_Q=5.1\%$, the Lindblad channel gives $p_{\CZ}=5.4234\times10^{-4}$.

\begin{figure*}[t]
\centering
\includegraphics[width=\textwidth]{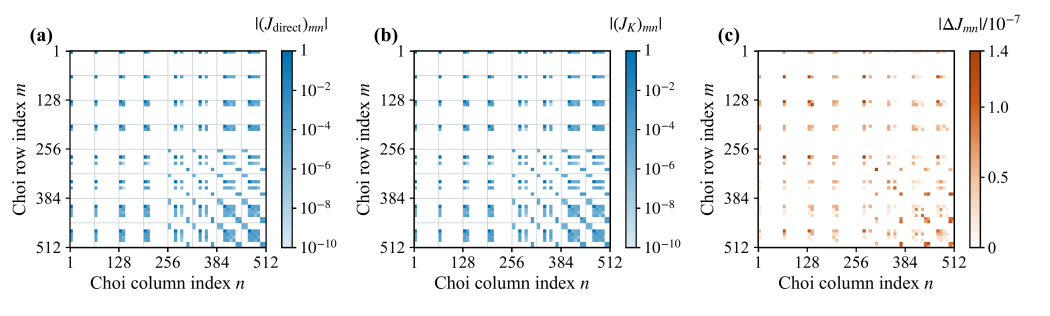}
\caption{Choi matrices of the baseline $\CZZ$ channel from direct Liouvillian propagation and Kraus reconstruction. Each tile shows the maximum entry magnitude in an $8\times8$ block of the $512\times512$ Choi matrix. Row and column indices $m=64u+\mu+1$ and $n=64v+\nu+1$ combine computational inputs $u,v\in\{0,\dots,7\}$ and four-level outputs $\mu,\nu\in\{0,\dots,63\}$.
(a) Direct Liouvillian propagation $|(J_{\mathrm{direct}})_{mn}|$.
(b) Kraus reconstruction $|(J_K)_{mn}|$ using $124$ retained modes. Panels (a,b) use a logarithmic color scale with white tiles below $10^{-10}$.
(c) Entrywise absolute difference $|\Delta J_{mn}|=|(J_K-J_{\mathrm{direct}})_{mn}|$ on a linear scale in units of $10^{-7}$.}
\label{fig:choi_validation}
\end{figure*}

We also optimize a single-pulse, phase-modulated $\CZ$ gate~\cite{jandura2022} at $R=5.18235\,\mu\mathrm{m}$ with the same $\sin^2$ ramps. Minimizing $(1-F_{\mathrm{loc}})+\Gamma\tau$ gives a first-order fault estimate of $4.80\times10^{-4}$ at $T=0.230\,\mu\mathrm{s}$, with $1-F_{\mathrm{loc}}=2.3\times10^{-8}$ and $\tau=0.0845\,\mu\mathrm{s}$. With this reference, the two $\CZZ$ fault ratios increase to $6.32$ and $3.20$, both above the break-even values in Table~\ref{tab:common_scale}. At fixed $p_{\CZZ}$ the per-gate crossovers in Eq.~\eqref{eq:per_gate_crossover} shift by at most about $0.02$ percentage points. The circuit tests in Appendix~\ref{app:fit_methods} pair the $0.60\,\mu\mathrm{s}$ $\CZZ$ at $R=4.75\,\mu\mathrm{m}$ with the matched two-pulse $\CZ$ at $R=5.18235\,\mu\mathrm{m}$.

\section{Channel Reconstruction and Numerical Validation}
\label{app:channel_reconstruction}

For $n_g$ atoms, the Lindblad map $\mathcal E$ in Eq.~\eqref{eq:lindblad} takes $2^{n_g}$-dimensional inputs to $4^{n_g}$-dimensional outputs. Its unnormalized Choi operator is
\begin{equation}
	J=\sum_{u,v=0}^{2^{n_g}-1}|u\rangle\langle v|
	\otimes\mathcal E(|u\rangle\langle v|).
	\label{eq:app_choi}
\end{equation}
We propagate all $4^{n_g}$ basis operators through $100$ segments for $\CZZ$ or $200$ for $\CZ$ ($100$ per interval $t_p$). Four symmetric Strang substeps per segment give $400$ and $800$ substeps, respectively. In each substep of duration $h$, exact single-atom dissipative maps for $h/2$ precede and follow unitary evolution under the segment Hamiltonian for $h$.

Let $\lambda_{\max}$ be the largest eigenvalue of $J$. We retain eigenvalues above $\max(10^{-12},10^{-13}\lambda_{\max})$. For each retained eigenpair $(\lambda_k,|v_k\rangle)$, the index order in Eq.~\eqref{eq:app_choi} gives
\begin{equation}
 \langle\mu|K_k|u\rangle=\sqrt{\lambda_k}\,\langle u,\mu|v_k\rangle,
 \label{eq:app_kraus_elements}
\end{equation}
where $u$ and $\mu$ label the input and output states, respectively. We obtain $25$ Kraus operators for $\CZ$ and $124$ for the baseline $\CZZ$.

Before Pauli twirling, we compare the Choi matrices obtained by Kraus reconstruction and by direct exponentiation of the full Lindblad generator on each piecewise-constant pulse segment [Figs.~\ref{fig:choi_validation}(a) and~\ref{fig:choi_validation}(b)]. For the matched $\CZ$, the largest absolute entrywise difference is $1.48\times10^{-9}$ and the relative Frobenius difference is $1.35\times10^{-9}$. For the baseline $\CZZ$, the corresponding differences are $1.35\times10^{-7}$ and $1.45\times10^{-7}$ [Fig.~\ref{fig:choi_validation}(c)]. The smallest eigenvalue of the baseline $\CZZ$ Choi matrix before truncation is $-6.8\times10^{-21}$, and the trace-preservation residual after truncation is $\|\sum_\alpha K_\alpha^\dagger K_\alpha-\Id\|_F=5.0\times10^{-13}$.

Independent Python and Mathematica implementations give maximum absolute differences of $1.15\times10^{-13}$ in the baseline $\CZZ$ fault probabilities and $1.78\times10^{-13}$ in a two-pulse $\CZ$ benchmark at $|\Omega|_{\max}/2\pi=5.5\,\mathrm{MHz}$, $V/2\pi=1300\,\mathrm{MHz}$, $\Gamma=10^4\,\mathrm{s}^{-1}$, and $f_Q=5.0\%$.

\section{Joint Fault Distributions and Decay-Rate Scaling}
\label{app:erasure_reduction}

\begin{figure*}[t]
\centering
\includegraphics[width=\textwidth]{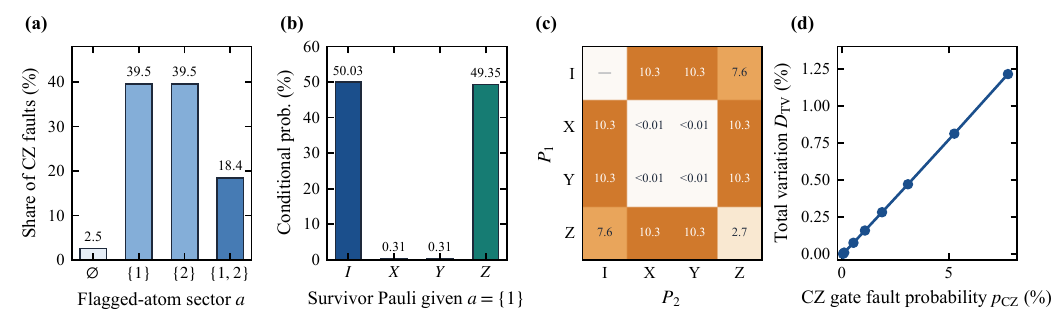}
\caption{Fault statistics of the matched $\CZ$ channel.
(a) Percentages of gate faults in each flag sector $a$, including the unflagged sector $a=\varnothing$.
(b) Pauli probabilities (\%) on the surviving atom given $a=\{1\}$, identical by symmetry for $a=\{2\}$.
(c) Pauli probabilities (\%) conditional on an unflagged fault. The dash excludes $II$ from the normalization.
(d) Total variation distance $D_{\mathrm{TV}}$ of the normalized fault distribution from the $^{171}\mathrm{Yb}$ baseline versus $p_{\CZ}$, obtained from direct four-level Lindblad integrations up to $150\times$ the baseline decay rate $\Gamma_0$.}
\label{fig:cz_erasure_distributions}
\end{figure*}

\begin{figure*}[!tbp]
\centering
\includegraphics[width=\textwidth]{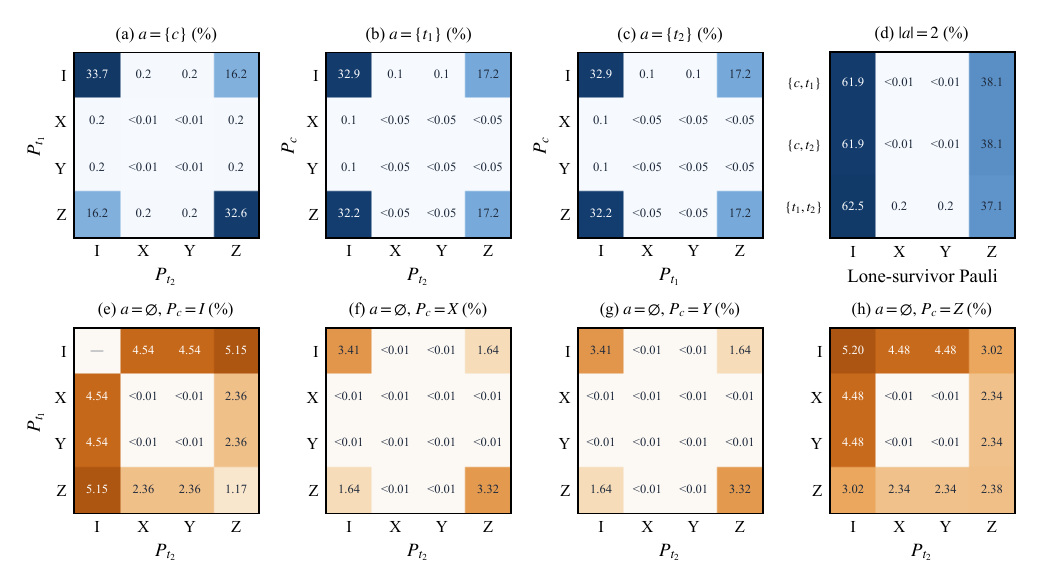}
\caption{Conditional Pauli probabilities (\%) for the baseline $\CZZ$ gate. Blue panels show the surviving atoms after an erasure. Orange panels show unflagged faults.
(a--c) Each panel is normalized separately for the indicated single flag, $a=\{c\}$, $\{t_1\}$, or $\{t_2\}$. Panel (a) includes the smaller contributions omitted from Fig.~\ref{fig:erasure_conditioned_structure}(b).
(d) Each row is normalized for the indicated pair of flags.
(e--h) Each panel fixes the control Pauli $P_c=I,X,Y,Z$, respectively. The four panels together sum to $100\%$ up to rounding. The dash in (e) excludes $III$.}
\label{fig:merged_erasure_distributions}
\end{figure*}

\subsection{Erasure projection and conditional Pauli faults}

For each Kraus operator, we project each output atom onto
$\{|0\rangle,|1\rangle\}$ or $\{|r\rangle,|e\rangle\}$, reset the
flagged atoms in $a$ to $|1\rangle$, and apply the local phase
correction $Z_{\mathrm{loc}}$. Factoring out the ideal gate $U_g$
gives computational subspace operators $B_{a,k}U_g$ with
$\sum_{a,k}B_{a,k}^{\dagger}B_{a,k}=\Id$. Pauli twirling assigns
the joint weight
$\widetilde{p}(a,Q)=4^{-n_g}\sum_k|\Tr(Q^\dagger B_{a,k})|^2$
to a flag pattern $a$ and an $n_g$-qubit Pauli string $Q$.
The drive couples only $|1\rangle$ to $|r\rangle$. Each flagged
site therefore contributes the factor $|1\rangle\langle 1|=(I-Z)/2$
to the reset operator, giving
\begin{equation}
	\widetilde{p}(a,Q)=
	\begin{cases}
		2^{-|a|}\Pr(a,P), & Q_j\in\{I,Z\}\ \forall j\in a,\\
		0,&\text{otherwise},
	\end{cases}
	\label{eq:selective_reset_twirl}
\end{equation}
where $P$ agrees with $Q$ on the survivors and acts as $I$ on $a$. Summing over the $2^{|a|}$ assignments of $I$ and $Z$ on the flagged sites recovers $\Pr(a,P)$. All flagged events and all nonidentity unflagged events contribute to $p$. For the input-averaged channel, the probability of at least one flag is $p_E=pR_e$.

\begin{table*}[t]
	\caption{Input-state dependence of three-atom Lindblad erasure probabilities ($\times 10^{-3}$) for the $1.045\,\mu\mathrm{s}$ $\CZZ$ pulse at $\Gamma=5680\,\mathrm{s}^{-1}$ and $f_Q=5.1\%$. Columns list the total heralded erasure probability $p_E$ and the probabilities of single-atom ($\{c\}$, $\{t_1\}$, $\{t_2\}$) and multi-atom ($|a|\ge 2$) erasure sectors.}
	\label{tab:input_state_erasure}
	\footnotesize
	\setlength{\tabcolsep}{8pt}
	\begin{ruledtabular}
		\begin{tabular}{lccccc}
			Input state & $p_E$ & $\{c\}$ & $\{t_1\}$ & $\{t_2\}$ & $|a|\ge 2$\\
			\hline
			Maximally mixed $\Id/8$ & 2.957 & 0.615 & 0.833 & 0.833 & 0.677\\
			$|+\rangle_c\otimes|++\rangle$ & 2.957 & 0.615 & 0.833 & 0.833 & 0.677\\
			$|+\rangle_c\otimes(|00\rangle+|11\rangle)/\sqrt{2}$ & 3.008 & 0.864 & 0.735 & 0.735 & 0.674\\
			$|+\rangle_c\otimes(|01\rangle+|10\rangle)/\sqrt{2}$ & 2.907 & 0.366 & 0.931 & 0.931 & 0.680\\
			$|+\rangle_c\otimes|00\rangle$ & 1.495 & 1.495 & 0.000 & 0.000 & 0.000\\
			$|+\rangle_c\otimes|01\rangle$ & 2.907 & 0.366 & 0.000 & 1.861 & 0.680\\
			$|+\rangle_c\otimes|11\rangle$ & 4.520 & 0.233 & 1.470 & 1.470 & 1.348\\
		\end{tabular}
	\end{ruledtabular}
\end{table*}

Table~\ref{tab:input_state_erasure} compares specific input states. The product state $|+\rangle^{\otimes 3}$ and the maximally mixed state $\Id/8$ give the same erasure probabilities. The two inputs with Bell-state targets have similar $p_E$ but control-only flag probabilities differing by a factor of $0.864/0.366\simeq 2.36$. At every gate we use the distribution for $\Id/2^{n_g}$.

For the baseline channels, phase errors account for about $98\%$ or more of the nonidentity Pauli weight on surviving atoms after one or two erasures [Figs.~\ref{fig:cz_erasure_distributions}(a)--\ref{fig:cz_erasure_distributions}(c) and~\ref{fig:merged_erasure_distributions}].

For unflagged faults, consider strings with $X$ or $Y$ on at least two sites. The largest individual probability per pulse is $9.21\times10^{-12}$ for $\CZ$ and $9.10\times10^{-11}$ for $\CZZ$. The respective sums are $3.68\times10^{-11}$ and $1.71\times10^{-9}$.

\subsection{Decay-rate scaling}

To test the fixed fault weights used in circuit scans, we define $q_\Gamma(a,P)=\Pr_\Gamma(a,P)/p(\Gamma)$ for each fault.
Direct integration gives
$D_{\mathrm{TV}}=\tfrac12\sum_{(a,P)\ne(\varnothing,I^{\otimes n_g})}
|q_\Gamma(a,P)-q_{\Gamma_0}(a,P)|$. The distance is below $0.85\%$
over the $\CZ$ threshold range with dephasing in
Fig.~\ref{fig:cz_erasure_distributions}(d).
For $\CZZ$ (Table~\ref{tab:czz_decay_scaling}), $D_{\mathrm{TV}}=2.24\%$
at $p_{\CZZ}=10.05\%$.

Rare second-order unflagged strings carrying $X$ or $Y$ on at least two sites grow quadratically with $\Gamma$. Their combined weight rises from $3.31\times 10^{-8}$ under linear scaling of the baseline spectrum to $6.50\times 10^{-7}$ under direct integration at $\Gamma=20\Gamma_0$ ($p_{\CZZ}=5.89\%$), five orders of magnitude below the total gate fault probability. Rescaling a fixed table makes every retained string linear in $p$, irrespective of its order in $\Gamma$. Consequently, the small total variation distance does not establish the asymptotic logical scaling of the underlying decay model.

To quantify correlations relevant to corner $X$ measurements,
let $F_i\in\{0,1\}$ denote the indicator of $P_{t_i}\in\{Y,Z\}$.
Given a control-only erasure, we define the excess joint flip
probability
\begin{equation}
\begin{aligned}
	\Delta_Z={}&\Pr(F_1=1,F_2=1\mid\{c\})\\
	&-\Pr(F_1=1\mid\{c\})\Pr(F_2=1\mid\{c\}).
\end{aligned}
\label{eq:app_phase_correlation}
\end{equation}
At the baseline decay rate, the probability of an odd corner
flip is $33.1\%$. Independent target errors with the same
single-target marginals give $50.0\%$.

For a single erasure on a matched $\CZ$ gate, by contrast, the flagged atom's $X$ outcome flips with probability $1/2$ independently of the survivor's Pauli error [Eq.~\eqref{eq:selective_reset_twirl}], while the survivor carries $Y$ or $Z$ with probability $49.7\%$ [Fig.~\ref{fig:cz_erasure_distributions}(b)]. Each outcome therefore has a marginal flip probability near $1/2$, and the joint probability of both local flips is approximately $24.8\%$ ($25.0\%$ for a double erasure).

\begin{table}[!tbp]
  \caption{Lindblad decay-rate scaling of the normalized $\CZZ$ fault distribution at $f_Q=5.1\%$, starting from the $^{171}\mathrm{Yb}$ baseline $\Gamma_0=5.68\times10^3\,\mathrm{s}^{-1}$. Sector weights are percent shares of all gate faults, with $\{t_i\}$ and $\{c,t_i\}$ giving single-branch shares ($i=1,2$). The pure-Pauli probability $\Pr(ZZ\mid\{c\})$ and total variation distance $D_{\mathrm{TV}}$ are in percent, and $\Delta_Z$ from Eq.~\eqref{eq:app_phase_correlation} is in percentage points (pp), so $8.44$~pp corresponds to $\Delta_Z=0.0844$.}
  \label{tab:czz_decay_scaling}
  \footnotesize
  \setlength{\tabcolsep}{3.0pt}
  \begin{ruledtabular}
    \begin{tabular}{lrrrrrr}
      $\Gamma$ ($10^3\,\mathrm{s}^{-1}$) & 5.68 & 11.36 & 56.8 & 113.6 & 198.8 & 329.4 \\
      $p_{\CZZ}$ (\%) & 0.304 & 0.606 & 2.991 & 5.885 & 10.048 & 16.042 \\
      \hline
      $\varnothing$    &  2.62 &  2.63 &  2.72 &  2.84 &  3.02 &  3.28 \\
      $\{c\}$          & 20.25 & 20.24 & 20.16 & 20.06 & 19.91 & 19.68 \\
      $\{t_i\}$        & 27.42 & 27.39 & 27.18 & 26.93 & 26.55 & 25.98 \\
      $\{c,t_i\}$      &  8.26 &  8.26 &  8.33 &  8.42 &  8.54 &  8.73 \\
      $\{t_1,t_2\}$    &  5.12 &  5.14 &  5.30 &  5.50 &  5.79 &  6.21 \\
      $\{c,t_1,t_2\}$  &  0.66 &  0.67 &  0.78 &  0.91 &  1.10 &  1.40 \\
      \hline
      $\Pr(ZZ\mid\{c\})$ & 32.56 & 32.55 & 32.49 & 32.41 & 32.29 & 32.11 \\
      $\Delta_Z$ (pp)    & 8.44 & 8.43 & 8.38 & 8.30 & 8.19 & 8.02 \\
      $D_{\mathrm{TV}}$ (\%) & 0.00 & 0.07 & 0.60 & 1.27 & 2.24 & 3.70 \\
    \end{tabular}
  \end{ruledtabular}
\end{table}

\section{Circuit Schedules, Fault-Distance Bounds, and Erasure-Aware Decoding}
\label{app:schedules_decoding}

\subsection{Circuit schedules and equivalence without round dephasing}

On an unrotated planar patch of odd distance $d$, data qubits occupy $(2i,2j)$ with $0\le i,j<d$ and $(2i+1,2j+1)$ with $0\le i,j<d-1$, and check ancillas occupy the mixed-parity sites. Each memory shot runs $d$ syndrome-extraction rounds followed by destructive data-qubit readout in the $X$ or $Z$ basis. Each round has four entangling layers, after which every data qubit independently incurs a round-dephasing $Z$ error with probability $p_{Z,\mathrm{idle}}$.

In the $\CZ$ circuit, an ancilla couples to one neighbor per layer in the bulk [Fig.~\ref{fig:css_surface_scheme}(c)]. In the native $\CZZ$ circuit, ancillas with even $x$ use layers 1 and 2, and those with odd $x$ use layers 3 and 4. Each bulk ancilla couples to its horizontal pair in one layer and its vertical pair in the other, with the horizontal pair addressed first when $\lfloor x/2\rfloor+\lfloor y/2\rfloor$ is even. A weight-three boundary check uses one $\CZZ$ on the paired neighbors and one $\CZ$ on the remaining link.

The periodic cluster has $L$ layers. Each contains $L^2/2$ eight-qubit rings [Fig.~\ref{fig:cluster_scheme}(c)] on one checkerboard sublattice of an $L\times L$ lattice, for $L^3/2$ rings in total. In the sequential Pauli-frame simulation we apply $\CZ$ gates to $(q_1,q_2),(q_2,q_3),\dots,(q_8,q_1)$. In the native circuit the $\CZZ$ controls are $q_2,q_4,q_6,q_8$, each coupled to its two collinear corner neighbors. We then perform fusions and apply the interlayer links in increasing layer order.

For per-layer faults we group the ring gates into two layers. The first $\CZ$ layer acts on the pairs $(q_1,q_2)$, $(q_3,q_4)$, $(q_5,q_6)$, and $(q_7,q_8)$. The second acts on $(q_2,q_3)$, $(q_4,q_5)$, $(q_6,q_7)$, and $(q_8,q_1)$. The $\CZZ$ layers use controls $(q_2,q_6)$ and $(q_4,q_8)$. Idle ring qubits also incur the per-layer noise.

Each cluster shot tracks two spatial logical parities. We sum the vertical edge readout flips at $x=0$ over all $y$ and layers, and the horizontal edge readout flips at $y=0$ over all $x$ and layers, each modulo two. We compare these two bits with the recovery parities across the same cuts. Each intralayer edge qubit incurs an independent $Z$ error with probability $p_{Z,\mathrm{idle}}$ before its $X$ readout. Both the planar boundary and cluster interlayer $\CZ$ gates have fault probability $p$ in threshold scans and fixed probability $p_{\CZ}$ in scans of $\rho=p_{\CZZ}/p_{\CZ}$.

We compare the two schedules using identical per-gate fault samples and a common decoder calibration. In the two-layer control we also group interlayer $\CZ$ links by the parity of the lower layer, even before odd. We test both $\CZZ$ pulses at $p_{\mathrm{op}}=0.05\%$ per gate, the per-atom model at $p_{\mathrm{op}}=1.15\%$ (Appendix~\ref{app:fit_methods}), and the point in Fig.~\ref{fig:decoding_overheads}(a). The relative changes in logical failure probability are at most $2.3\%$, with all $95\%$ intervals including zero.

The schedule matters more when the unflagged channel includes correlated bit flips. At $R_e=90\%$ with a depolarizing complement and $p_{\mathrm{op}}=0.55\%$ per gate, we use $10^6$ independent pairs of shots per gate set. The two-layer schedule changes $p_L$ by $0.1\%\,[-4.1\%,4.5\%]$ for $\CZ$ and by $34.3\%\,[30.3\%,38.4\%]$ for $\CZZ$ (paired log-ratio $95\%$ intervals). At $L=4$, $R_L$ rises from $1.49$ to $2.00$. The sequential estimate of $1.50$ in Table~\ref{tab:supplementary_checks} uses a separate sample. In the two-layer schedule, two-target bit flips can reach both neighboring edge qubits from more ring-gate locations.

Local Hadamards on the data qubits implement the planar $X$ couplings, and each gate's erasure check precedes the closing Hadamards. At $p_{Z,\mathrm{idle}}=0$, Hadamards on the odd--odd data sublattice map the CSS circuit to the planar XZZX circuit, including its preparation and readout. The two memories give identical failure counts in matched scans over $d=5,7,9,11$. Finite-size-scaling fits over $p_{\CZ}\in[6.23\%,8.30\%]$ give a common per-gate threshold of $p_{\mathrm{th}}^{\CZ}=8.04\%\,[7.93\%,8.18\%]$. Scanning the native $\CZZ$ circuit along $p_{\CZZ}=1.56\,p_{\CZ}$ over $p_{\CZZ}\in[9.63\%,12.00\%]$ gives $p_{\mathrm{th}}^{\CZZ}=11.23\%\,[11.01\%,11.45\%]$.

\subsection{Fault-distance bounds}

For a specified number of rounds and set of allowed faults, $w$ is the smallest number of faulty gates that flip a logical observable while leaving every detector unchanged. This finite-circuit quantity can differ from the code distance. We propagate individual Pauli faults to the detectors and the observable, then test successive weights with a binary mixed-integer program ($60\,\mathrm{s}$ per weight).

Taking the smaller minimum over $X$ and $Z$ readout gives identical bounds for the two native planar circuits (Table~\ref{tab:fault_distance}). The $\CZ$ circuits give $w=d$ for all four fault classes at $d=3,5$. At $d=7$ we verified a graphlike fault distance of seven in Stim.

\begin{table}[!tbp]
\caption{Minimum undetected fault weights $w$ for the native CSS and planar XZZX circuits at the indicated round counts. Dominant unflagged faults include the 31 baseline $\CZZ$ strings with $\Pr(\varnothing,P)>10^{-8}$. Integers are exact minima, inequalities are certified lower bounds, and $[3,4]$ combines a lower bound of three with a known weight-four fault.}
\label{tab:fault_distance}
\footnotesize
\begin{ruledtabular}
\begin{tabular}{lccc}
Allowed gate faults & $d=3$ & $d=5$ & $d=7$ \\
Extraction rounds & 3 & 2 & 2 \\
\hline
Arbitrary Pauli & 2 & 3 & $[3,4]$ \\
Dominant unflagged & 3 & 5 & $\geq 4$ \\
Single-site $Z$ & 3 & 5 & 7 \\
Any pure-$Z$ string & 3 & 5 & $\geq 6$ \\
\end{tabular}
\end{ruledtabular}
\end{table}

The arbitrary-Pauli search includes all 63 nonidentity $\CZZ$ strings, including $IXX$ on $(c,t_1,t_2)$ before the closing Hadamards. The probability cutoff in the dominant unflagged set omits rare strings, including two-target bit flips, that have nonzero weight in the full channel. Both searches admit all 15 nonidentity strings on boundary $\CZ$ gates. The two $Z$ rows allow phase flips on one participant or on any nonempty subset at a gate.

For the periodic cluster we test one spatial logical parity over four layers. At $L=4$, both gate sets give $w=4$ for dominant unflagged faults and for pure-$Z$ faults. At $L=6$ we find $w\geq4$ for dominant unflagged faults. For pure-$Z$ faults the bound is $w\geq5$ on fusion and interlayer gates alone and $w\geq4$ when ring gates are included.

\subsection{Erasure-aware matching decoders}

For planar MWPM, we split each four-detector event caused by an ancilla $X$ fault propagating to two data qubits into two graph edges. Let $q_{e,k}$ be the marginal probability that fault location $k$ flips edge $e$, conditioned on the observed erasure pattern at that gate. Independent gates and round dephasing give the edge parity bias $\eta_e=\prod_k(1-2q_{e,k})$. The matching weight is $\ln[(1+\eta_e)/(1-\eta_e)]$ for $\eta_e>0$ and zero otherwise. Site-resolved decoding evaluates $q_{e,k}$ from the conditional channel table across all flag patterns, including $a=\varnothing$. Gate-pooled decoding assigns zero weight to the edges associated with a flagged gate.

Intralayer $X$ outcomes and the $Z_iZ_j$ parities measured via $X_c$ define spatial and interlayer edges, respectively. In the main simulations, corner $i$ belongs to the ring with the smaller row-major index. Applying the correction in Eq.~\eqref{eq:ring_feedforward} on the opposite ring changes the error chain by a contractible four-edge loop. The syndrome and spatial winding are therefore unchanged, although the choice of zero-weight edges can affect the recovery. Except for the controls in Appendix~\ref{app:pairedcontrols}, at each operating point we estimate a baseline flip probability $q_e$ for each edge type from $1024$ independent calibration shots in the direct simulations and $4096$ in the importance-sampling runs of Fig.~\ref{fig:hardware_overheads}, and assign weight $\ln[(1-q_e)/q_e]$.

At a flagged fusion, gate-pooled decoding sets the interlayer edge and both neighboring intralayer edges to zero weight. For a control-only flag $a=\{c\}$, the skip-edge decoder sets the interlayer edge to zero weight, keeps the two intralayer weights, and adds an edge between the outer cell detectors with weight $\ln[(1-q_{\mathrm{odd}})/q_{\mathrm{odd}}]$, where $q_{\mathrm{odd}}$ is the conditional probability from the gate channel that surviving target errors reverse the parity of the two corner $X$ outcomes, equal to $0.331$ at the $^{171}\mathrm{Yb}$ baseline. The single-target terms $IZ$ and $ZI$ reverse this parity, while $II$ and $ZZ$ preserve it. Whenever at least one target is flagged, the decoder uses the gate-pooled weights.

\section{Finite-Size Scaling, Circuit Controls, and Operation Overheads}
\label{app:fit_methods}

\subsection{Per-gate threshold fits}

Let $x=(p-p_{\mathrm{th}})d^{1/\nu}$, with $d$ replaced by $L$ for the cluster. We fit $(p_{\mathrm{th}},\nu,A,B,C)$ by maximizing the binomial likelihood of the logical failure counts at each $p$ and size under the model
\begin{equation}
    \operatorname{logit}p_L(p,d)=A+Bx+Cx^2.
    \label{eq:fss_fit}
\end{equation}
For each sampled planar fault configuration, we decode the $X_L$ and $Z_L$ readout bases on the same fault record and count one logical failure if either recovery fails. In the per-gate threshold scans each entangling gate has fault probability $p$, and $p_{Z,\mathrm{idle}}=0.5\,p$. For each of $500$ parametric bootstrap samples, we draw binomial failure counts at the fitted probabilities and refit Eq.~\eqref{eq:fss_fit}. Table~\ref{tab:fss_summary} gives the fit windows and the central $95\%$ intervals for $p_{\mathrm{th}}$.

With $p_{Z,\mathrm{idle}}=0$, the two planar $\CZ$ circuits give a common threshold of $8.04\%$ (Appendix~\ref{app:schedules_decoding}), close to the $8.2\%$ reported for planar XZZX at $98\%$ erasure conversion in Ref.~\cite{sahay2023}. For the cluster under fixed-basis corner fusion, fits without round dephasing over $L=6,8,10$ give $5.94\%$ for $\CZ$ and $8.46\%$ for $\CZZ$ with skip-edge decoding.

\begin{table*}[t]
 \caption{Per-gate thresholds at $p_{Z,\mathrm{idle}}=0.5\,p$ from Eq.~\eqref{eq:fss_fit}. The fits use $d=7,9,11,13$ for the planar memories and $L=6,8,10,12$ for the cluster. Brackets give $95\%$ bootstrap confidence intervals. The last three columns give the fitted exponent $\nu$, binomial deviance and degrees of freedom, and the corresponding goodness-of-fit probability.}
 \label{tab:fss_summary}
 \footnotesize
 \setlength{\tabcolsep}{7pt}
 \begin{ruledtabular}
  \begin{tabular}{lccccc}
   Architecture and circuit & Window (\%) & $p_{\mathrm{th}}$ (\%) [95\% CI] & $\nu$ & $D/\mathrm{dof}$ & $p_{\mathrm{dev}}$ \\
   \hline
   Standard CSS, $\CZ$                             & $[3.3,4.5]$   & $3.98\,[3.93,4.04]$   & 1.12 & $33.0/35$ & 0.565 \\
   Standard CSS, $\CZZ$                            & $[4.3,5.9]$   & $5.44\,[5.34,5.58]$   & 1.30 & $42.8/31$ & 0.077 \\
   Planar XZZX, $\CZ$                              & $[4.5,6.1]$   & $5.38\,[5.32,5.44]$   & 0.95 & $27.1/31$ & 0.665 \\
   Planar XZZX, $\CZZ$                             & $[6.6,8.9]$   & $7.73\,[7.65,7.83]$   & 0.93 & $28.7/35$ & 0.767 \\
   Hybrid-fusion cluster, $\CZ$                    & $[3.1,4.2]$   & $3.77\,[3.72,3.81]$   & 1.07 & $23.0/31$ & 0.850 \\
   Hybrid-fusion cluster, $\CZZ$ (gate-pooled)     & $[4.2,5.7]$   & $5.06\,[5.00,5.12]$   & 0.89 & $32.1/31$ & 0.413 \\
   Hybrid-fusion cluster, $\CZZ$ (skip-edge) & $[4.2,5.7]$ & $5.09\,[5.04,5.15]$   & 0.87 & $40.8/31$ & 0.111 \\
  \end{tabular}
 \end{ruledtabular}
\end{table*}

\subsection{Subthreshold break-even fits}

At fixed $p_{\CZ}$ and $p_{Z,\mathrm{idle}}=0.5\,p_{\CZ}$, we fit $\operatorname{logit}p_L^{\CZZ}(\rho)=a+b\ln\rho$ by binomial maximum likelihood and solve $p_L^{\CZZ}(\rho_*)=p_L^{\CZ}$ using the observed $\CZ$ failure rate. Table~\ref{tab:common_scale} uses $p_{\CZ}=2.5\%$ for CSS, $3.0\%$ for planar XZZX, and $2.4\%$ for the cluster. The fitting windows contain seven sampled ratios at $d=7$ or $L=6$ and five at $d=9$ or $L=8$. We resample the $\CZ$ reference and the fitted $\CZZ$ counts in each of $1000$ parametric bootstrap replicates. The full-scan quadratic fits shown in Fig.~\ref{fig:breakeven_scaling}(a) cross unity at $\rho=1.44$, $1.49$, and $1.95$ for CSS, planar XZZX, and the cluster, respectively.

In the threshold scans, the unreplaced $\CZ$ fault probability and the round dephasing increase with $p_{\CZZ}$. In the break-even scans, they remain at $p_{\CZ}$ and $0.5\,p_{\CZ}$. Thus $p_{\mathrm{th}}^{\CZZ}/p_{\mathrm{th}}^{\CZ}$ need not equal $\rho_*$. With gate pooling the cluster gives $\rho_*=1.93\,[1.83,2.04]$ at $L=6$ and $1.91\,[1.77,2.07]$ at $L=8$.

We repeated the fits at four $p_{\CZ}$ values per memory. The estimates range from $1.29$ to $1.56$ in $d=7$ CSS ($p_{\CZ}=1.8\%$--$3.0\%$), $1.41$ to $1.53$ in $d=7$ planar XZZX ($2.1\%$--$3.6\%$), and $1.95$ to $2.17$ in the $L=6$ cluster with skip-edge decoding ($1.6\%$--$2.8\%$). The four $95\%$ intervals for each memory have a common overlap.

The size scans in Figs.~\ref{fig:breakeven_scaling}(b) and~\ref{fig:breakeven_scaling}(c) test the fitted ratios at lower reference probabilities, using $20\,000$--$64\,000$ shots per point. We fix $(p_{\CZ},\rho)$ at $(2.1\%,1.44)$ for CSS, $(2.5\%,1.48)$ for planar XZZX, and $(2.0\%,1.95)$ for the cluster. At $L=12$ we test the fixed ratio $\rho=1.95$ and observe $33$ failures with $\CZ$ and $47$ with $\CZZ$ in $64\,000$ shots per circuit. The observed failure ratio is $1.42$, with a $95\%$ log-ratio interval of $[0.91,2.22]$ that includes unity.

Reanalyzing the same cluster samples with skip-edge decoding in place of gate pooling reduces the count from $387$ to $337$ failures in $24\,000$ shots at $L=6$ and from $147$ to $133$ in $32\,000$ shots at $L=8$.

\subsection{Circuit and decoder controls}

The depolarizing control of Sec.~\ref{sec:surface} holds the erasure-sector probabilities fixed. On each flagged atom we substitute a uniform $I,X,Y,Z$ Pauli for the $I/Z$ reset. Within each sector we distribute the nonidentity survivor weight uniformly among nonidentity Pauli strings on the surviving atoms. At $p_{Z,\mathrm{idle}}=0.5\,p$, the resulting $\CZ$ and $\CZZ$ thresholds are $3.04\%$ and $3.91\%$ for CSS, and $3.43\%$ and $4.54\%$ for planar XZZX.

In the cluster stage-isolation and post-selection controls of Fig.~\ref{fig:decoding_overheads}(a) at $L=6$, $p_{\CZ}=2.4\%$, $p_{\CZZ}=4.08\%$, and $p_{Z,\mathrm{idle}}=1.2\%$, the four post-selected circuit configurations are each evaluated on $20\,000$ assembled-cluster shots, recording $621$ ($\CZ/\CZ$), $635$ ($\CZZ/\CZ$), $544$ ($\CZ/\CZZ$), and $548$ ($\CZZ/\CZZ$) logical failures under gate-pooled decoding.

Applying skip-edge decoding to the same $\CZZ/\CZZ$ shots yields $504$ failures. Across these paired $\CZZ/\CZZ$ shots, $468$ fail under both decoders, $80$ fail under gate-pooled decoding alone, and $36$ fail under skip-edge decoding alone (two-sided exact McNemar $p=5.4\times 10^{-5}$). Disabling ring post-selection gives $844$ failures in $8192$ shots for $\CZ/\CZ$ and $804$ failures in $6144$ shots for $\CZZ/\CZZ$ under gate-pooled decoding.

Figure~\ref{fig:decoding_overheads}(c) compares the information supplied to the decoder at $p\simeq0.7\,p_{\mathrm{th}}^{\CZZ}$. For the $d=7$ native $\CZZ$ circuits, gate-pooled and site-resolved flags give $p_L=12.2\%$ and $1.85\%$ in CSS, and $26.7\%$ and $3.37\%$ in planar XZZX. For the $L=6$ native $\CZZ$ circuit of the cluster, the corresponding comparison gives $58.3\%$ with flags withheld from the decoder, $6.93\%$ with gate-pooled flags, and $6.67\%$ with skip-edge weights.

Two controls vary the joint $\CZZ$ channel at $d=7$ in planar XZZX. The first replaces the conditional two-survivor Pauli distribution in each single-erasure sector by the product of its marginals. The second redistributes weight among single-, double-, and triple-erasure sectors at fixed individual-atom erasure probabilities. Each changes the fault-conditioned distribution by a total variation distance of $3.6\%$. Across the five sampled $\rho$ values from $1.38$ to $1.72$ at $p_{\CZ}=3.0\%$, the largest absolute change in the measured $p_L$ is $0.029$ percentage points.

\subsection{Auxiliary operation overheads}

We combine independent auxiliary faults with the baseline $^{171}\mathrm{Yb}$ channels ($p_{\CZ}=5.42\times10^{-4}$, $\rho_0=5.60$) at $p_{Z,\mathrm{idle}}=5\times10^{-4}$. Given an auxiliary fault on atom $j$, we herald a reset with probability $\eta_{\mathrm{op}}$. Otherwise we draw an unflagged Pauli uniformly from $\{X_j,Y_j,Z_j\}$.

We use two twirled reset maps on the density operator $\hat{\rho}$,
\begin{equation*}
\begin{aligned}
\mathcal R_{j}^{\mathrm{phase}}(\hat{\rho})&=\tfrac12(\hat{\rho}+Z_j\hat{\rho} Z_j),\\
\mathcal R_{j}^{\mathrm{loss}}(\hat{\rho})&=\tfrac14\sum_{P\in\{I,X,Y,Z\}}P_j\hat{\rho} P_j .
\end{aligned}
\end{equation*}
The first models state-selective leakage from $|1\rangle$ followed by repumping into $|1\rangle$ [Eq.~\eqref{eq:selective_reset_twirl}]. The second follows from twirling the state-independent loss and reload map $\hat{\rho}\mapsto |1\rangle_j\langle 1|\otimes\Tr_j(\hat{\rho})$. Our auxiliary-only control retains round dephasing and all ideal gates, including boundary and interlayer $\CZ$ links, but sets the intrinsic gate fault probabilities to zero.

An auxiliary fault occurs with probability $p_{\mathrm{op}}$ per executed gate on one uniformly selected participant, independently per participating atom, or independently per live atom after each parallel entangling layer. The per-layer model counts four layers per planar round. A cluster requires two ring-preparation layers, two $\CZ$ or one $\CZZ$ fusion layer, and two interlayer $\CZ$ layers. We sample faults independently across layers and discard any ring with a flag.

The baseline $\CZZ$ pulse takes $T_{\CZZ}/(2T_{\CZ})\simeq2.10$ times as long as the pair it replaces. We compare failures per shot at fixed round dephasing, omitting extra errors from differences in execution time. Gate channels determine the planar conditional weights and cluster corner-parity probabilities. Independent calibration shots give the baseline cluster edge weights (Appendix~\ref{app:schedules_decoding}).

At $\eta_{\mathrm{op}}=0.95$, we use the fitted $\rho_*$ of Table~\ref{tab:common_scale} to estimate when the first-order effective fault ratio falls below $\rho_*$. For per-gate faults and $\rho_*>1$, Eq.~\eqref{eq:per_gate_crossover} gives $p_{\mathrm{op}}/p_{\CZ}>(\rho-\rho_*)/(\rho_*-1)$. For per-atom faults the effective probabilities are $p_{\CZ}+2p_{\mathrm{op}}$ and $\rho p_{\CZ}+3p_{\mathrm{op}}$, giving
\begin{equation}
	(2\rho_*-3)\,p_{\mathrm{op}}
	> (\rho-\rho_*)\,p_{\CZ},
	\label{eq:phase_boundary_atom}
\end{equation}
which requires $\rho_*>3/2$ for a first-order crossover at $\rho>\rho_*$.

At $\rho_0=5.60$, Eq.~\eqref{eq:per_gate_crossover} gives per-gate crossovers of $0.20\%$ for the cluster, $0.47\%$ for planar XZZX, and $0.51\%$ for CSS. Substituting $\rho=2.83$ for the $0.60\,\mu\mathrm{s}$ pulse at the same $\rho_*$ lowers these estimates to $0.05\%$, $0.15\%$, and $0.17\%$, respectively.

\onecolumngrid
\begin{figure*}[!p]
	\centering
	\includegraphics[width=\textwidth]{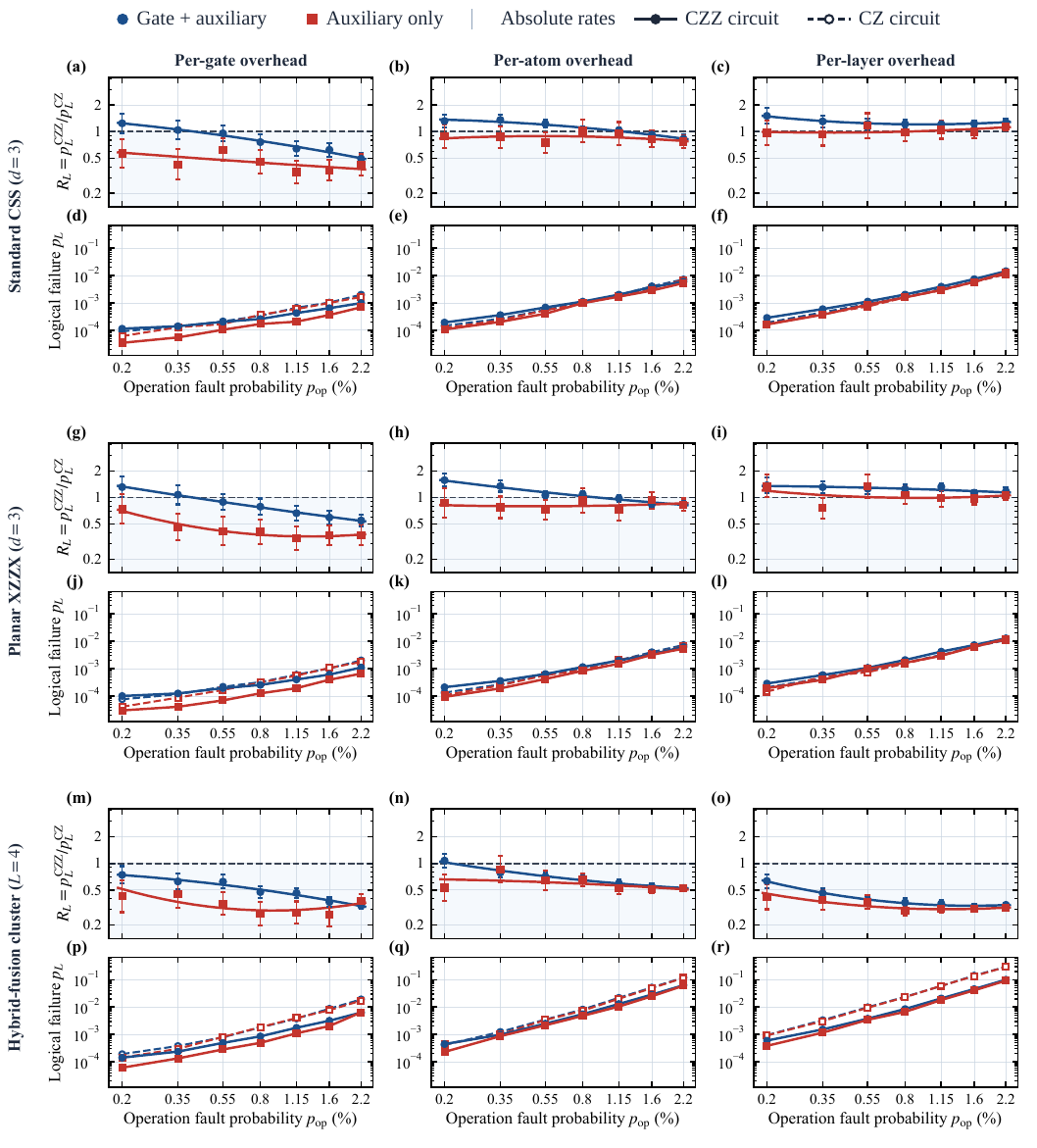}
	\caption{Direct simulations with baseline gate faults and auxiliary faults sampled independently (blue circles) or with auxiliary faults alone (red squares). Both retain fixed round dephasing and use $\eta_{\mathrm{op}}=0.95$. The combined model uses $\rho_0=5.60$. Unlike Fig.~\ref{fig:hardware_overheads}, these estimates exclude importance samples. Columns count auxiliary faults per gate, per participating atom, and per layer. Panels (a--f), (g--l), and (m--r) show $d=3$ CSS, $d=3$ planar XZZX, and the $L=4$ cluster, respectively. For each memory, the upper row shows $R_L=p_L^{\CZZ}/p_L^{\CZ}$ with conditional binomial fits on the log-ratio scale, a dashed line at unity, and shading for $R_L<1$. The lower row shows $p_L$ for $\CZZ$ (solid, filled) and $\CZ$ (dashed, open). Error bars show $95\%$ confidence intervals.}
	\label{fig:hardware_aux_only}
\end{figure*}

\begin{figure*}[!p]
	\centering
	\includegraphics[width=\textwidth]{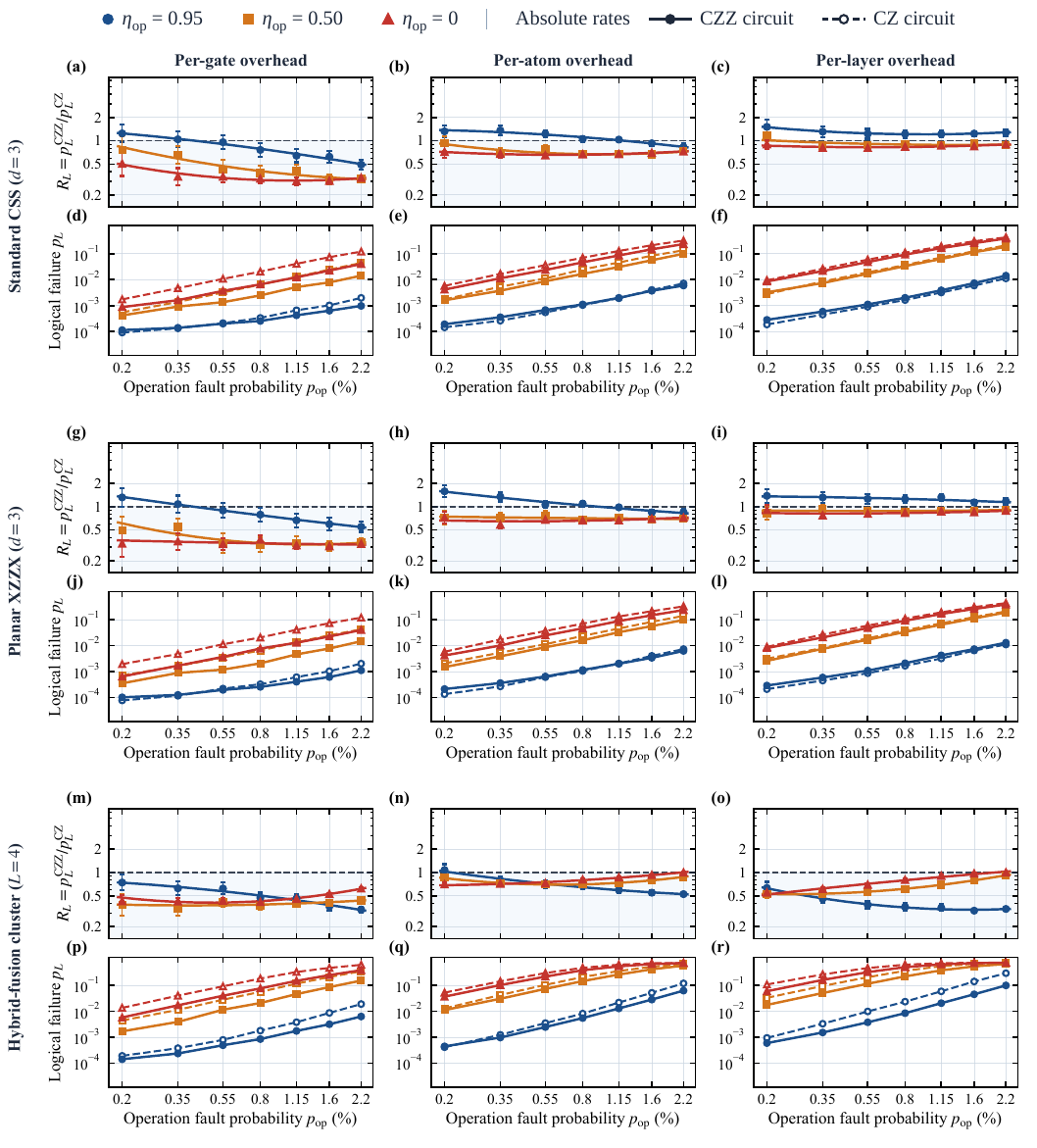}
	\caption{Probability $\eta_{\mathrm{op}}$ of heralding an auxiliary fault, varied at fixed intrinsic gate channels ($\rho_0=5.60$). Blue circles, amber squares, and red triangles correspond to $\eta_{\mathrm{op}}=0.95$, $0.50$, and $0$, respectively. Panel layout, circuit markers, fits, and intervals follow Fig.~\ref{fig:hardware_aux_only}.}
	\label{fig:hardware_eta_sensitivity}
\end{figure*}

\begin{figure*}[!p]
	\centering
	\includegraphics[width=\textwidth]{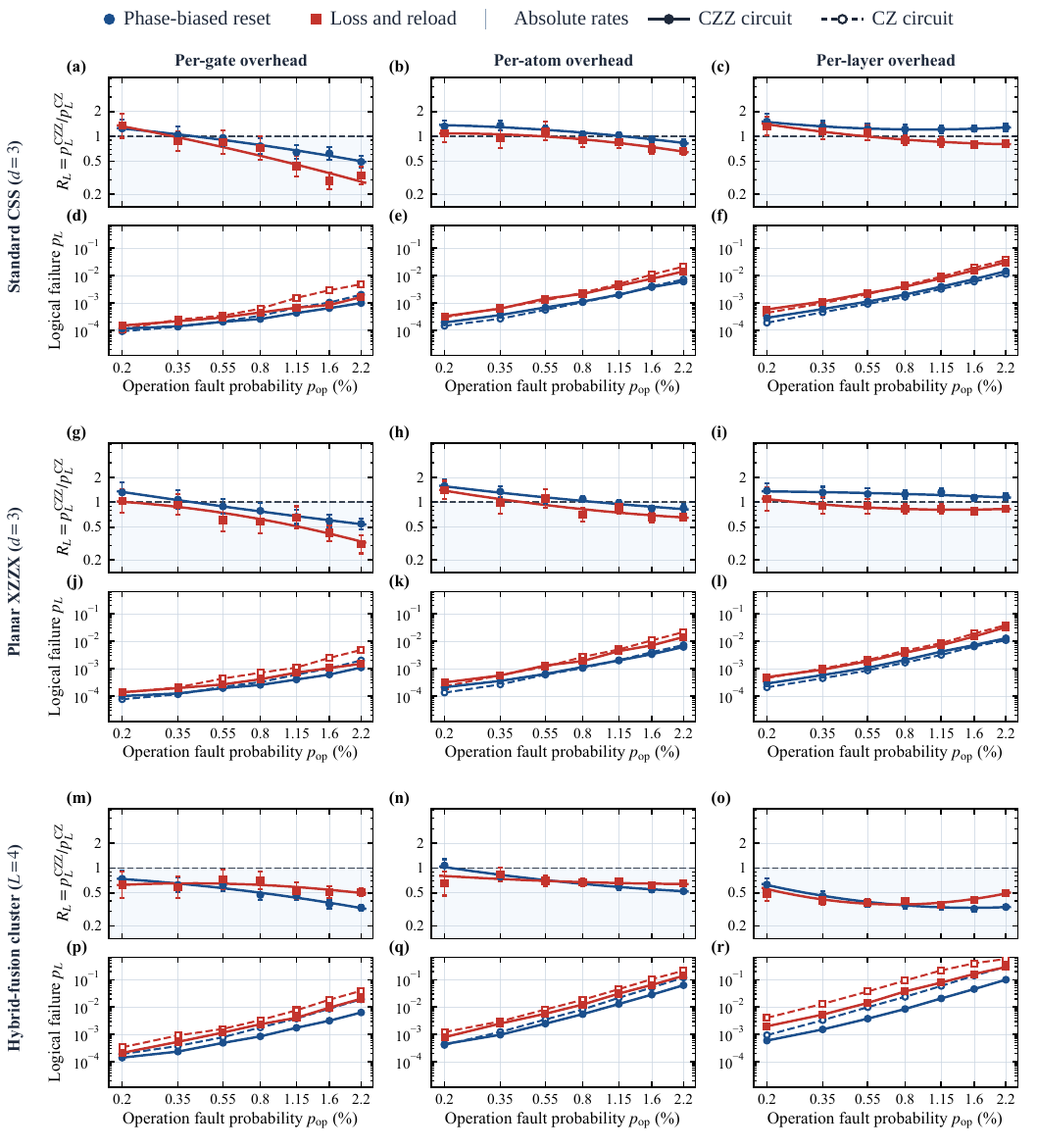}
	\caption{Phase-biased reset (blue circles) and state-independent loss and reload (red squares) at the $^{171}\mathrm{Yb}$ baseline ($\rho_0=5.60$). Both models herald $95\%$ of auxiliary faults. Panel layout, circuit markers, fits, and intervals follow Fig.~\ref{fig:hardware_aux_only}.}
	\label{fig:hardware_reset_channel}
\end{figure*}

\clearpage
\twocolumngrid
\emph{Sampling.} The scans in Figs.~\ref{fig:hardware_overheads} and~\ref{fig:hardware_aux_only}--\ref{fig:hardware_reset_channel} use approximately logarithmically spaced values of $p_{\mathrm{op}}$. A cluster shot counts one memory assembled from accepted rings. For Fig.~\ref{fig:hardware_overheads} we sample seven points from $0.20\%$ to $2.20\%$ at $d=3$ and $L=4$. Each planar point uses $6\times10^4$--$1.6\times10^6$ direct shots and each cluster point uses $2.5\times10^4$--$9\times10^5$. At $d=5$ and $L=6$ we sample five points from $0.55\%$ to $2.20\%$. Each planar point uses $1.25\times10^5$--$9\times10^6$ direct shots and each cluster point uses $5.12\times10^3$--$2\times10^6$.

We pool the direct estimates by inverse variance with independent importance samples ($3.28\times10^4$--$4.92\times10^5$ per planar point and $1.64\times10^4$--$9.83\times10^4$ per cluster point). At high expected fault counts we sample the original distribution $P$. Otherwise we use $Q=\alpha_0P+(1-\alpha_0)Q_{\mathrm{tilt}}$, choosing $\alpha_0$ according to the expected fault count ($0.08$ or $0.12$ for planar circuits, $0.08$ or $0.14$ for clusters). Thus $P/Q\le12.5$. The tilted component assigns $52\%$ to three ($d=3$, $L=4$) or four ($d=5$, $L=6$) whole-circuit Cram\'er tilts and $48\%$ to localized single-round or two-layer spatial corridors. Across the $216$ estimates forming $108$ ratios in Fig.~\ref{fig:hardware_overheads}, the absolute standardized differences between sampling methods have median $0.69$ and $95$th percentile $1.86$, consistent with standard normal fluctuations.

In Figs.~\ref{fig:hardware_aux_only}--\ref{fig:hardware_reset_channel}, the auxiliary-only and loss-and-reload controls at $\eta_{\mathrm{op}}=0.95$ use $5\times10^4$--$1.5\times10^6$ shots per $d=3$ planar point and $2.5\times10^4$--$5.2\times10^5$ per $L=4$ cluster point, with at least $32$ failures per point. The $\eta_{\mathrm{op}}=0.50$ and $0$ scans use $2.5\times10^4$--$10^5$ and $1.2\times10^4$--$3\times10^4$ shots per planar and cluster point, respectively.

\emph{Intervals and fits.} For independent circuit estimates with standard errors $\sigma_g$, the $95\%$ interval for $R_L$ is
\begin{equation*}
 R_L\exp(\pm1.96\,\sigma_{\ln}),\quad
 \sigma_{\ln}^2=\sum_{g\in\{\CZ,\CZZ\}}\left(\frac{\sigma_g}{p_L^g}\right)^2 .
\end{equation*}
For unpooled rare failures this variance approaches $1/k_{\CZZ}+1/k_{\CZ}$, where $k_g$ counts failures. The paired estimates in Appendix~\ref{app:pairedcontrols} account for covariance.

We fit $\ln R_L=b_0+b_1u+b_2u^2$ with $u=\ln p_{\mathrm{op}}-\overline{\ln p_{\mathrm{op}}}$. Figure~\ref{fig:hardware_overheads} uses weighted least squares with weights $(\sigma_{\ln}^2+0.04^2)^{-1}$ and penalty $0.15\,b_2^2$. Figures~\ref{fig:hardware_aux_only}--\ref{fig:hardware_reset_channel} use conditional binomial maximum likelihood.

The cluster failure probabilities in Fig.~\ref{fig:hardware_overheads} are conditional on successful ring preparation. We quantify the cost of retries by the mean number of preparation attempts per accepted ring, excluding the associated waiting time. For independent heralded events, the single-attempt ring acceptance is
\begin{equation}
	A_g=(1-p_gR_{e,g})^{N_g}\,(1-\eta_{\mathrm{op}}p_{\mathrm{op}})^{M_g},
	\label{eq:ring_acceptance_aux}
\end{equation}
with $(N_{\CZ},N_{\CZZ})=(8,4)$ and $(M_{\CZ},M_{\CZZ})=(8,4)$, $(16,12)$, and $(16,16)$ for per-gate, per-atom, and per-layer overhead, respectively. Without auxiliary faults, the baseline channels give $A_{\CZ}=99.58\%$ and $A_{\CZZ}=98.82\%$. At $p_{\mathrm{op}}=0.20\%$, the two circuits have nearly equal acceptance under per-gate ($98.07\%$) and per-atom ($96.59\%$) overhead, and at $2.20\%$ native $\CZZ$ raises it from $84.10\%$ to $90.82\%$ and from $71.02\%$ to $76.70\%$, reducing the mean number of preparation attempts per accepted ring $1/A_g$ from $1.19$ to $1.10$ and from $1.41$ to $1.30$. Under per-layer overhead, the two-layer ring preparation keeps the acceptance difference below $0.74$ percentage points across the scan.

\emph{Larger circuits.} Figures~\ref{fig:hardware_overheads}(d)--\ref{fig:hardware_overheads}(f) cover $p_{\mathrm{op}}=0.55\%$--$2.20\%$ at $d=5$ and $L=6$. For per-gate faults, $R_L$ falls from $0.69\,[0.51,0.93]$ to $0.38\,[0.31,0.45]$ in CSS and from $0.86\,[0.60,1.23]$ to $0.26\,[0.20,0.34]$ in planar XZZX. In the latter, all pointwise intervals lie below unity from $0.80\%$ onward. The cluster ratio falls from $0.32\,[0.23,0.44]$ to $0.17\,[0.14,0.20]$.

For per-atom faults the planar intervals include unity through $1.15\%$ and lie below it at $1.60\%$ and $2.20\%$. At $2.20\%$ the first-order ratio $(\rho_0 p_{\CZ}+3p_{\mathrm{op}})/(p_{\CZ}+2p_{\mathrm{op}})\simeq1.55$ exceeds the planar point estimates of $\rho_*$. Yet $R_L$ reaches $0.88\,[0.79,0.98]$ in CSS and $0.78\,[0.69,0.87]$ in XZZX, consistent with reduced exposure of check ancillas at fixed data-qubit exposure. The cluster ratio falls from $0.48\,[0.37,0.63]$ to $0.34\,[0.32,0.36]$ across the scan.

For per-layer faults at $2.20\%$, $R_L$ is $1.08\,[0.94,1.24]$ in CSS and $1.06\,[0.93,1.22]$ in planar XZZX. The cluster spans $0.16$--$0.22$ over the scan. At $2.20\%$, pooled $p_L$ is $37.0\%$ for $\CZ$ and $7.94\%$ for $\CZZ$.

\emph{Auxiliary-only control.} Figure~\ref{fig:hardware_aux_only} compares $R_L$ with ($R_{\mathrm{full}}$) and without ($R_{\mathrm{aux}}$) intrinsic gate faults at $\eta_{\mathrm{op}}=0.95$. With per-gate auxiliary faults and ideal entangling gates, the point estimates of $R_{\mathrm{aux}}$ lie below unity in all three memories at every sampled $p_{\mathrm{op}}$ from $0.20\%$ to $2.20\%$.

Under per-atom overhead with ideal entangling gates, the point estimates of $R_L$ span $0.73$--$1.02$ in the two $d=3$ planar codes and $0.51$--$0.86$ in the $L=4$ cluster. Under per-layer overhead, most planar intervals include unity, whereas the cluster ratios lie between $0.29$ and $0.42$. At $p_{\mathrm{op}}=2.20\%$, $R_{\mathrm{full}}/R_{\mathrm{aux}}$ ranges from $1.01$ to $1.11$ across the three memories under per-atom and per-layer overheads.

Under per-gate overhead, intrinsic gate faults have a larger effect on the $d=3$ planar circuits, where each native bulk check uses only two entangling gates. At $p_{\mathrm{op}}=1.60\%$, restoring intrinsic gate faults raises $R_L$ from $0.36\,[0.28,0.48]$ to $0.62\,[0.52,0.75]$ in standard CSS and from $0.37\,[0.29,0.48]$ to $0.59\,[0.49,0.71]$ in planar XZZX. At $2.20\%$, the corresponding increases are smaller, from $0.42\,[0.32,0.55]$ to $0.49\,[0.42,0.58]$ in standard CSS and from $0.38\,[0.29,0.49]$ to $0.55\,[0.47,0.64]$ in planar XZZX.

Figure~\ref{fig:hardware_eta_sensitivity} compares $\eta_{\mathrm{op}}\in\{0.95,0.50,0\}$ across all three overhead regimes and memories. At low $\eta_{\mathrm{op}}$ and small $p_{\mathrm{op}}$, phase-biased intrinsic $\CZZ$ faults and round dephasing contribute appreciably to the error budget. Planar XZZX then shows slightly stronger relative suppression than standard CSS. As $p_{\mathrm{op}}$ increases, unbiased $\{X,Y,Z\}$ auxiliary errors dominate and the two $d=3$ planar codes give similar ratios.

For the per-gate and per-atom models of Sec.~\ref{sec:hardware_phase} at $p_{\mathrm{op}}\in\{0.55\%,1.15\%\}$, we use $3\times10^4$--$4\times10^4$ shots at $d=5$ and $8\times10^3$--$10^4$ at $L=6$. For $\eta_{\mathrm{op}}\in\{0.50,0\}$, $R_L$ in the two $d=5$ planar codes is $0.15$--$0.29$ under per-gate overhead and $0.48$--$0.61$ under per-atom overhead. In the $L=6$ cluster at $p_{\mathrm{op}}=0.55\%$, the ratio reaches $0.18$--$0.22$ under per-gate overhead and $0.52$--$0.66$ under per-atom overhead. At $p_{\mathrm{op}}=1.15\%$ and $\eta_{\mathrm{op}}=0$, the absolute cluster failure probabilities reach $68.7\%$ for $\CZZ$ versus $73.8\%$ for $\CZ$ under per-atom overhead.

Figure~\ref{fig:hardware_reset_channel} tests sensitivity to the heralded reset mechanism at $\eta_{\mathrm{op}}=0.95$. Loss and reload add heralded $X_j$ and $Y_j$ errors while preserving the probability of a flag. At the three sampled overheads above $1\%$, absolute failure probabilities increase by factors of about $1.3$ to $3.8$. The two planar codes perform similarly when unbiased reset errors dominate. In the planar codes, reloading an ancilla between the two gates of a $\CZ$ pair produces $X_a$ or $Y_a$ with total probability $1/2$. Either can propagate to the second data target, whereas single-pulse $\CZZ$ extraction removes that intermediate reload step.

With loss and reload, the planar ratios at $p_{\mathrm{op}}=2.20\%$ decrease across all three spatial regimes relative to phase-biased resets, reaching $0.31$--$0.34$ under per-gate overhead and $0.66$ under per-atom overhead, and falling from above unity ($1.28\,[1.16,1.41]$ in CSS and $1.18\,[1.06,1.30]$ in planar XZZX) to below unity ($0.82\,[0.76,0.87]$ and $0.84\,[0.78,0.89]$) under per-layer overhead. The per-layer pointwise $95\%$ intervals lie below unity from $p_{\mathrm{op}}=1.15\%$ onward in CSS and $0.80\%$ onward in planar XZZX.

For $L=4$ and $p_{\mathrm{op}}>1\%$, the cluster ratios are near $0.51$ under per-gate overhead, $0.65$ under per-atom overhead, and $0.36$--$0.50$ under per-layer overhead. In both circuits, $X_j$ and $Y_j$ reload faults after the first interlayer $\CZ$ layer can propagate through the second.

\subsection{Low-overhead points, shorter pulse, and gate erasure fraction}

\begin{table*}[!tbp]
\caption{Direct simulations with $N$ shots per circuit at $p_{Z,\mathrm{idle}}=5\times10^{-4}$ and $\eta_{\mathrm{op}}=0.95$ per auxiliary fault. Absolute failure probabilities are in units of $10^{-4}$. Ratios and $95\%$ log-ratio intervals use unrounded estimates. The baseline channels are given in Table~\ref{tab:gate_comparison}. For the shorter $\CZZ$ pulse, the $\CZ$ reference samples are reused at $p_{\mathrm{op}}=0$ in both memories and at $0.05\%$ and $0.10\%$ in the cluster. In the last group, unflagged depolarizing (dep.) or phase-only ($Z$) errors replace some heralded faults in both baseline channels.}
\label{tab:supplementary_checks}
\footnotesize
\setlength{\tabcolsep}{6pt}
\begin{ruledtabular}
\begin{tabular}{llccccc}
Gate channels & Memory & $p_{\mathrm{op}}$ (\%) & $N$ ($10^6$) & $p_L^{\CZ}$ ($10^{-4}$) & $p_L^{\CZZ}$ ($10^{-4}$) & $R_L=p_L^{\CZZ}/p_L^{\CZ}$ \\
\hline
\multicolumn{7}{l}{\emph{Baseline pulses}}\\
Baseline & $d=3$ planar XZZX & 0.00 & 12 & 0.18 & 0.57 & $3.12\,[2.68,3.64]$ \\
 & $L=4$ cluster & 0.00 & 8 & 0.36 & 0.55 & $1.52\,[1.31,1.76]$ \\
 & & 0.05 & 4 & 0.65 & 0.76 & $1.17\,[0.99,1.38]$ \\
 & & 0.10 & 4 & 0.94 & 0.98 & $1.05\,[0.91,1.21]$ \\
\hline
\multicolumn{7}{l}{\emph{Shorter $\CZZ$ pulse with the same $\CZ$ reference}}\\
$0.60\,\mu\mathrm{s}$ $\CZZ$ & $d=3$ planar XZZX & 0.00 & 12 & 0.18 & 0.26 & $1.42\,[1.19,1.69]$ \\
 & & 0.10 & 8 & 0.38 & 0.46 & $1.21\,[1.04,1.41]$ \\
 & & 0.15 & 8 & 0.56 & 0.59 & $1.04\,[0.92,1.19]$ \\
 & & 0.25 & 8 & 0.86 & 0.68 & $0.79\,[0.71,0.89]$ \\
 & & 0.55 & 3 & 2.16 & 1.31 & $0.61\,[0.53,0.69]$ \\
 & $L=4$ cluster & 0.00 & 8 & 0.36 & 0.38 & $1.04\,[0.89,1.23]$ \\
 & & 0.02 & 4 & 0.42 & 0.38 & $0.92\,[0.74,1.14]$ \\
 & & 0.05 & 4 & 0.65 & 0.47 & $0.72\,[0.60,0.87]$ \\
 & & 0.10 & 4 & 0.94 & 0.61 & $0.65\,[0.55,0.76]$ \\
 & & 0.35 & 2 & 3.87 & 1.93 & $0.50\,[0.44,0.56]$ \\
\hline
\multicolumn{7}{l}{\emph{Reduced intrinsic erasure fraction at fixed total gate fault probabilities}}\\
$R_e=90\%$ (dep.) & $d=3$ planar XZZX & 0.55 & 2 & 2.42 & 15.0 & $6.21\,[5.64,6.84]$ \\
 & & 1.15 & 2 & 7.01 & 18.2 & $2.59\,[2.44,2.76]$ \\
 & $L=4$ cluster & 0.55 & 1 & 9.51 & 14.3 & $1.50\,[1.38,1.63]$ \\
 & & 1.15 & 1 & 42.2 & 28.3 & $0.67\,[0.64,0.70]$ \\
$R_e=70\%$ (dep.) & $d=3$ planar XZZX & 0.55 & 2 & 3.34 & 51.8 & $15.5\,[14.3,16.8]$ \\
 & & 1.15 & 2 & 8.48 & 55.8 & $6.58\,[6.25,6.93]$ \\
 & $L=4$ cluster & 0.55 & 1 & 14.6 & 44.4 & $3.04\,[2.86,3.22]$ \\
 & & 1.15 & 1 & 51.1 & 67.4 & $1.32\,[1.27,1.37]$ \\
$R_e=40\%$ (dep.) & $d=3$ planar XZZX & 0.55 & 2 & 4.92 & 106.1 & $21.6\,[20.2,23.0]$ \\
 & & 1.15 & 2 & 10.9 & 111.6 & $10.3\,[9.8,10.7]$ \\
 & $L=4$ cluster & 0.55 & 1 & 22.9 & 100.1 & $4.37\,[4.17,4.57]$ \\
 & & 1.15 & 1 & 68.8 & 136.9 & $1.99\,[1.93,2.05]$ \\
$R_e=70\%$ ($Z$) & $d=3$ planar XZZX & 0.55 & 2 & 2.83 & 4.04 & $1.43\,[1.28,1.59]$ \\
 & & 1.15 & 2 & 6.92 & 7.12 & $1.03\,[0.95,1.11]$ \\
 & $L=4$ cluster & 0.55 & 1 & 13.1 & 17.4 & $1.33\,[1.24,1.43]$ \\
 & & 1.15 & 1 & 50.3 & 37.4 & $0.74\,[0.71,0.77]$ \\
\end{tabular}
\end{ruledtabular}
\end{table*}

Table~\ref{tab:supplementary_checks} compares the two pulses at $p_{\CZ}=5.4234\times10^{-4}$ and $p_{Z,\mathrm{idle}}=5\times10^{-4}$. Without auxiliary faults we count $220$ failures for $\CZ$ and $687$ for baseline $\CZZ$ in $1.2\times10^7$ shots per circuit at $d=3$ in planar XZZX. The cluster counts at $L=4$ are $290$ and $441$ in $8\times10^6$ shots per circuit. With per-gate auxiliary faults, the cluster intervals include unity at $0.05\%$ and $0.10\%$. The ratios are $0.84\,[0.69,1.02]$ at $0.20\%$ and $0.63\,[0.54,0.74]$ at $0.35\%$ [Fig.~\ref{fig:hardware_overheads}(a)].

For the $0.60\,\mu\mathrm{s}$ pulse we reconstruct the four-level channel from Appendix~\ref{app:pulse_phase} and update the decoder weights. Without auxiliary faults, the short $\CZZ$ pulse gives $312$ failures in planar XZZX and $303$ in the cluster, with the same sample sizes and shared $\CZ$ reference. The independent $\CZZ$ samples give short-to-baseline failure ratios of $0.45\,[0.40,0.52]$ and $0.69\,[0.59,0.79]$. In the cluster they are $0.62\,[0.51,0.74]$ at $p_{\mathrm{op}}=0.05\%$ and $0.62\,[0.52,0.72]$ at $0.10\%$. These ratios include changes in pulse shape, spacing, and decoding. The controls in Appendix~\ref{app:pairedcontrols} hold the decoder fixed.

To lower $R_e$ at fixed intrinsic fault probability, we transfer heralded weight in each baseline channel to nonidentity unflagged errors within the computational subspace. The model excludes undetected leakage that persists across gates. We retain all original unflagged errors. The added weight follows a depolarizing distribution~\cite{wu2022,sahay2023} or a uniform distribution over nonidentity strings in $\{I,Z\}^{\otimes n_g}$.

For a common $R_e$ the native gate carries $\rho_0$ times as much unflagged probability as $\CZ$. A depolarizing complement adds two-target bit flips that can shorten undetected fault paths (Table~\ref{tab:fault_distance}). At $R_e=90\%$, $R_L$ exceeds unity at both sampled overheads in planar XZZX and falls below unity only at $1.15\%$ in the cluster. The phase-only complement adds no new bit flips. At $R_e=70\%$ it reduces the ratios by up to an order of magnitude relative to the depolarizing complement, bringing planar XZZX close to break-even and restoring the cluster advantage at $1.15\%$. The cluster entries in Table~\ref{tab:supplementary_checks} use the sequential ring schedule. Appendix~\ref{app:schedules_decoding} tests the two-layer schedule on independent samples.
\subsection{Paired controls for fusion correlations and fault composition}
\label{app:pairedcontrols}

We use a separate implementation of the periodic cluster with the geometry of Fig.~\ref{fig:cluster_scheme} and the sequential schedule of Appendix~\ref{app:schedules_decoding}. We reconstruct the baseline channels from the two-pulse parameters in Appendix~\ref{app:pulse_phase} and the $100$ relative phases read from the vector trace in Fig.~\ref{fig:gate_characterization}(a). Before rescaling, we obtain $p_{\CZ}=5.4234\times10^{-4}$, $p_{\CZZ}=3.0366\times10^{-3}$, and $q_{\mathrm{odd}}=0.33110$. The samples are independent of those in Figs.~\ref{fig:decoding_overheads} and~\ref{fig:hardware_overheads} and Table~\ref{tab:supplementary_checks}.

We condition on the absence of flags during ring preparation and apply corner-parity feedforward to the two adjacent edges of the northern ring. The layers are staggered by half a cell in each spatial direction. Fusion ancilla outcomes connect cell detectors one layer above and below the fusion, giving two matching graphs on alternating layers. In each spatial direction we sum the two residual winding parities modulo two and count a failure if either sum is odd. At $L=4$ we merge parallel edges with identical winding labels by retaining the lower weight. All intervals in these controls are pointwise and conditional on the decoder calibration.

\emph{Fusion correlations.} At the $L=6$ point of Fig.~\ref{fig:decoding_overheads}(a) we generate $10^5$ paired shots. Each pair shares all flags, control outcomes, and other faults. At fusions with $a=\{c\}$ we replace the surviving targets' conditional joint distribution by the product of its marginals. Their outcomes enter only through parity. A shared uniform variate samples parity flips with probabilities $0.33110$ and $0.49993$, respectively. We fix the three directional weights using $1024$ separate baseline shots. The skip-edge weight uses either the original or the modified parity probability.

We define the effect of removing correlations as the failure probability with the product distribution minus that with the joint distribution. Gate pooling gives $2751$ and $2755$ failures for the product and joint distributions, respectively. Skip-edge decoding gives $2634$ (fixed weight) or $2653$ (updated weight) for the product and $2568$ for the joint distribution. The discordant counts (product only, joint only) are $(8,12)$, $(79,13)$, and $(146,61)$ in that order. The first two tests keep the decoder fixed. The third also updates the skip-edge weight. Intervals in Sec.~\ref{sec:breakeven_correlations} use the standard error of the paired differences of failure indicators.

Updating only the skip-edge weight on the product samples changes $p_L$ by $0.019$ percentage points $[-0.005,0.043]$.

\emph{Logical observables and feedforward conventions.} Counting any nonzero spatial winding on either graph as a failure adds $15$ failures with gate pooling and $12$ with skip-edge decoding in the $10^5$ joint-channel trials above. The respective failure probabilities increase from $2.755\%$ to $2.770\%$ and from $2.568\%$ to $2.580\%$. Under this criterion, the three product-minus-joint changes are $-0.005$, $0.065$, and $0.085$ percentage points.

In a separate scan with the independent implementation at $L=6$ and $p_{\CZ}=2.4\%$, we compared both criteria and both choices of feedforward ring. Northern-ring and row-major ordering differ at the periodic boundary. We used the same fault samples, held the baseline calibration fixed, and assigned zero-weight edges according to the chosen ring. We sampled $3\times10^4$ trials at each $\rho=1.70,1.85,1.95,2.05$ and another $3\times10^4$ for the $\CZ$ reference. Across the four combinations, the fitted $\rho_*$ ranges from $1.908$ to $1.916$ with gate pooling and from $1.991$ to $1.994$ with skip-edge decoding. Paired $95\%$ bootstrap intervals ($3000$ resamples) for the change in $\rho_*$ on switching from northern-ring to row-major feedforward with Eq.~\eqref{eq:cluster_logical_failure} are $[-0.022,0.037]$ and $[-0.032,0.035]$, respectively.

\emph{Rate and composition.} For the $L=4$ cluster let $Q_B$ denote the normalized distribution conditional on a baseline $\CZZ$ fault. We construct a synthetic distribution $Q_S$ by rescaling the unflagged, single-flag, and multiple-flag classes to probabilities $0.0226$, $0.6384$, and $0.3390$. Within the control-only class we further rescale odd and even corner flips to $0.238$ and $0.762$. We preserve the relative probabilities within each reweighted group. Ring screening removes the control-only branch, so its parity reweighting affects only fusion. Control-only flags account for $0.1722$ of all faults in the synthetic distribution.

We combine each conditional distribution $Q_j$, $j\in\{B,S\}$, with the baseline or optimized fault probability $p_i$, $i\in\{B,O\}$. With $(p_B,p_O)=(3.037,1.537)\times10^{-3}$ and $\delta_0$ the no-fault distribution, the four channels are
\begin{equation}
 \mathcal P_{ij}=(1-p_i)\delta_0+p_i Q_j.
 \label{eq:ratecomposition}
\end{equation}
We keep the reference $\CZ$ rate and round dephasing of Sec.~\ref{sec:pulse_test}. For per-gate auxiliary faults we compose the independent channels, combining site flags by union and Pauli strings by multiplication. For each $p_{\mathrm{op}}$ the four distributions share the same decoder, with directional weights calibrated on $32\,768$ separate baseline shots and fixed skip probability $0.33110$.

\begin{table}[!t]
\caption{Logical failure probabilities in units of $10^{-5}$ for the $L=4$ native circuit [Eq.~\eqref{eq:ratecomposition}]. The short-pulse rows use its total fault probability. The synthetic distribution matches three statistics of that pulse (Table~\ref{tab:supplementary_checks} gives the full-channel results). Brackets give pointwise $95\%$ intervals.}
\label{tab:composition_control}
\footnotesize
\setlength{\tabcolsep}{1.7pt}
\begin{ruledtabular}
\begin{tabular}{@{}cccc@{}}
\shortstack{$\CZZ$ fault\\rate} & \shortstack{Conditional\\distribution} & $p_{\mathrm{op}}=0$ & $p_{\mathrm{op}}=0.05\%$\\
\hline
Baseline & Baseline & $6.13\,[5.68,6.61]$ & $7.53\,[6.95,8.17]$\\
Short pulse & Baseline & $4.00\,[3.68,4.35]$ & $5.30\,[4.85,5.80]$\\
Baseline & Synthetic & $5.56\,[5.16,5.99]$ & $7.02\,[6.48,7.61]$\\
Short pulse & Synthetic & $3.76\,[3.46,4.10]$ & $5.09\,[4.65,5.58]$\\
\end{tabular}
\end{ruledtabular}
\end{table}

For each column of Table~\ref{tab:composition_control} we use $1.2\times10^6$ common importance samples. At each location we average the four event tables, after conditioning on acceptance for ring gates, multiply all nontrivial event probabilities by six, and adjust the no-fault probability to normalize.

For each model we average the failure indicator times the product of the local likelihood ratios. Log-scale intervals use the sample covariance of these weighted indicators, including the covariance between models for ratios. An independent check with a factor of four and $3\times10^5$ samples per column gives compatible results.

At zero auxiliary noise the reconstructed baseline gives $p_L=6.13\times10^{-5}$, compared with $441/(8\times10^6)=5.51\times10^{-5}$ in the original simulation (Table~\ref{tab:supplementary_checks}). With the decoder fixed, changing only the fault rate or only the conditional distribution gives ratios to the reconstructed baseline of $0.652\,[0.629,0.677]$ and $0.907\,[0.895,0.918]$, respectively. At $p_{\mathrm{op}}=0.05\%$ they are $0.704\,[0.680,0.728]$ and $0.932\,[0.920,0.945]$.

\section{Five-Level Blackbody-Radiation Sensitivity}
\label{app:bbr_sensitivity}
We use a first-order jump expansion to test residual interactions with leaked atoms. For $^{171}\mathrm{Yb}$ at $n=75$, $\Gamma=5680\,\mathrm{s}^{-1}$ and $f_Q=5.1\%$. Radiative decay (route $R$) populates low-lying neutral states $|e\rangle$ with $f_e=33.9\%$ and $\alpha_e=0$. Blackbody radiation (route $B$) populates nearby Rydberg levels $|r'\rangle$ with $f_{r'}=61.0\%$ and $V_{rr'}=\alpha V_{jk}$~\cite{wu2022}. We set $\alpha_{r'}=\alpha$. After atom $j$ jumps to $s\in\{e,r'\}$, the other $n_g-1$ atoms evolve under
\begin{equation}
	H_{\mathrm{eff}}^{(j,s)}(t) = H_{\mathrm{rem}}(t)
	+ \alpha_s\sum_{k\neq j} V_{jk}\,n_k
	- \frac{i\Gamma}{2}\sum_{k\neq j} n_k.
	\label{eq:bbr_ham}
\end{equation}
Here $H_{\mathrm{rem}}$ acts on $k\ne j$. The pre-jump propagator $U_{\mathrm{eff}}^{(n_g)}$ is generated by $H(t)-(i\Gamma/2)\sum_{l=1}^{n_g}n_l$, and $U_{\mathrm{eff}}^{(j,s)}$ by Eq.~\eqref{eq:bbr_ham}. The single-jump map is
\begin{equation}
\begin{aligned}
	\mathcal{E}_{j,s}^{(1)}(\hat{\rho})
	&= f_s\Gamma \int_0^{T} dt\,
	U_{\mathrm{eff}}^{(j,s)}(T,t)\,|s\rangle_j\langle r|\,
	U_{\mathrm{eff}}^{(n_g)}(t,0)\,\hat{\rho} \\
	&\quad \times U_{\mathrm{eff}}^{(n_g)\dagger}(t,0)\,|r\rangle_j\langle s|\,
	U_{\mathrm{eff}}^{(j,s)\dagger}(T,t).
\end{aligned}
	\label{eq:first_order_jump}
\end{equation}

We integrate Eq.~\eqref{eq:first_order_jump} over jump times using $1600$ midpoint steps per pulse. Doubling the resolution from $800$ steps changes every multi-atom share in Fig.~\ref{fig:erasure_conditioned_structure}(c) by less than $0.001$ percentage points. After projection, reset to $|1\rangle$, local phase correction, and Pauli twirling, the $\CZZ$ channel at $\alpha=0$ gives $\Pr(II\mid\{c\})=34.10\%$ and $\Pr(ZZ\mid\{c\})=33.16\%$. The four-level Lindblad results are $33.70\%$ and $32.56\%$, respectively.

Let $\Pr_1$ denote the unnormalized event weights summed over the branches of Eq.~\eqref{eq:first_order_jump}, with total weight $E$. Each jump flags atom $j$. Any partner left in $|r\rangle$ is also flagged. The multi-atom fraction in Fig.~\ref{fig:erasure_conditioned_structure}(c) is $\Pr_1(|a|\ge2)/E=(RB+BB)/E$, where $RB$ and $BB$ are the multi-atom weights from routes $R$ and $B$, respectively. Since $\alpha_e=0$, $RB/E$ stays near $6.90\%$ for $\CZ$ and $8.30\%$ for $\CZZ$.

For $\CZ$, blockade lowers $BB/E$ from $12.42\%$ at $\alpha=0$ to below $0.15\%$ at all sampled $\alpha\in[0.25,2.00]$. For $\CZZ$, control--target blockade lowers it from $14.94\%$ to $4.05\%$ at $\alpha=0.25$. Stronger target--target interactions detune the surviving target's return to $|1\rangle$, raising $BB/E$ to $11.01\%$ at $\alpha=2.00$. Across the nonzero samples, $\Pr_1(a=\{c\})/E$ rises from its zero-interaction value of $20.51\%$ to $25.70\%$--$25.72\%$. The corresponding $\Pr(ZZ\mid\{c\})$ and $\Delta_Z$ are $26.05\%$--$29.62\%$ and $9.15$--$9.84$ percentage points, compared with $33.16\%$ and $8.63$ percentage points at $\alpha=0$.

\end{document}